\documentclass[a4paper,preprintnumbers,showpacs,twocolumn,superscriptaddress,nofootinbib,amsmath,amssymb]{revtex4-1}
\usepackage{color,hyperref}
\usepackage{times}
\usepackage{mathrsfs}
\hypersetup{
    colorlinks=true,
    linkcolor=blue,
    citecolor=magenta,
    filecolor=magenta,
    urlcolor=blue
    }
\usepackage{graphicx}
\usepackage{dcolumn}
\usepackage{bm}
\usepackage{orcidlink}

\newcommand{\MBH}{M_{\rm BH}}
\newcommand{\Ups}{\Upsilon}
\newcommand{\rin}{r_{0}}

\graphicspath{{figures/}}

\begin{document}

\title{Black hole surrounded by a galactic halo with an inner edge}

\author{Bobir Toshmatov\,\orcidlink{0000-0002-7853-186X}}
\email[Corresponding author: ]{toshmatov@astrin.uz}
\affiliation{New Uzbekistan University, Movarounnahr street 1, Tashkent 100000, Uzbekistan}
\affiliation{Ulugh Beg Astronomical Institute, Astronomy street 33, Tashkent 100052, Uzbekistan}

\author{Ozodbek Rahimov\,\orcidlink{0000-0002-6035-8333}}
\email{o.rahimov@tsue.uz}
\affiliation{Tashkent State University of Economics, Islom Karimov street 49, 100066, Uzbekistan}

\author{Zden\v{e}k Stuchl\'{i}k\,\orcidlink{0000-0003-2178-3588}} 
\email{zdenek.stuchlik@physics.slu.cz} 
\affiliation{Research Centre for Theoretical Physics and Astrophysics, Institute of Physics, Silesian University in Opava, Bezru\v{c}ovo n\'{a}m. 13, CZ-74601 Opava, Czech Republic}

\begin{abstract}
In this paper, we present an exact solution of the Einstein equations that describes a black hole surrounded by a halo of matter with the Hernquist-type density and with an inner edge at the radius $\rin$. The matter is the Einstein cluster, i.e., an anisotropic fluid with tangential pressure only. In contrast to the known solutions of this type, the metric is written in elementary functions (logarithms and rational functions) for any $\rin$. We show that for $\rin\geq 6\MBH$ the halo consists of particles on stable circular orbits and all energy conditions are satisfied. Then, we study the circular orbits, the epicyclic frequencies and the precession of the periapsis, the shadow, and the axial gravitational perturbations of this spacetime. Between the horizon and the edge, the spacetime is the Schwarzschild one with a rescaled time, therefore the light ring, the innermost stable circular orbit and the epicyclic frequencies are redshifted by one constant factor, which is given in closed form. The halo changes the sign of the precession of the periapsis at the radius $r_p\approx(3\MBH^2a^2/M)^{1/3}$, where $M$ and $a$ are the mass and the length scale of the halo. The shadow seen by an observer located inside the halo at the radius $r_o$ is larger than the Schwarzschild one by the fraction $\approx Mr_o/[a(a+r_o)]$, which is smaller than the value $M/a$ for the distant observer. Finally, we calculate the axial quasinormal modes with high accuracy and show that they differ from the redshifted Schwarzschild modes only by the relative amount $\approx-0.02\,M\MBH/a^2$.
\end{abstract}

\maketitle

\section{Introduction}\label{sec:intro}

It is well known that black holes (BHs) are not isolated objects. Almost every large galaxy has a supermassive BH in its center~\cite{Kormendy2013}, and this BH is surrounded by stars, gas and a halo of dark matter~\cite{Bertone2005}. The images of the supermassive BHs obtained by the Event Horizon Telescope (EHT)~\cite{EHT2019,EHT2022}, the detection of gravitational waves~\cite{LIGO2016} and the future space-based detectors such as LISA~\cite{LISA2017} make it important to understand how the environment changes the signals that come from the vicinity of a BH~\cite{Barausse2014,Eda2013,Macedo2013,Kavanagh2020}. To answer this question in a fully relativistic way, one needs a spacetime that is a solution of the Einstein equations that contains both the BH and the matter around it.

Such relativistic solution has recently been obtained by Cardoso \textit{et al.}~\cite{Cardoso2022}. They had used the construction of Einstein cluster~\cite{Einstein1939}, in which the matter consists of many particles moving on circular orbits in all possible directions. On average, this matter is an anisotropic fluid with zero radial pressure and nonzero tangential pressure~\cite{Boehmer2007}. By choosing the mass function properly, they obtained in closed form the metric of a BH inside a halo with the Hernquist density profile~\cite{Hernquist1990}. This solution has been widely used to study the quasinormal ringing~\cite{Konoplya2021,Pezzella2025}, the motion of particles and the epicyclic oscillations~\cite{Stuchlik2021,Destounis2023}, tidal effects~\cite{Liu2022}, the shadow and the optical appearance~\cite{Xavier2023,Macedo2024} and the gravitational waves from extreme-mass-ratio inspirals~\cite{Cardoso2022PRL}. Solutions for other density profiles and other types of matter were obtained in~\cite{Konoplya2022,Jusufi2023,Daghigh2022,Liu2025,Yang2026}, and numerical solutions for generic profiles in~\cite{Figueiredo2023,Speeney2024}.

The Hernquist profile is a member of the family of the density profiles introduced by Dehnen~\cite{Dehnen1993} and generalized by Zhao~\cite{Zhao1996}. The metrics of BHs surrounded by halos of the Dehnen type have also been obtained with other approaches~\cite{Pantig2022,Gohain2024,AlBadawi2025,Uktamov2025}, where the metric is constructed from the density profile or from the mass function of the halo, and the quasinormal modes, the shadow, the motion of particles and the gravitational waves in these spacetimes have been actively studied~\cite{Jha2025,AlBadawi2025b,AlBadawi2025c,Toshmatov2025,Alloqulov2025,Toshmatov2026,Gong2026}. The Dehnen-type and other halos were also used as the sources of regular BHs~\cite{Konoplya2026,Lutfuoglu2025}. We note that the metrics obtained from the Newtonian rotation curves~\cite{Xu2018} are not exact solutions for the matter that they are supposed to describe~\cite{Bolokhov2025}. In the present paper, we use the approach of the Einstein cluster, where the matter content is fixed from the beginning.

The solution of~\cite{Cardoso2022} has, however, a weak point. The matter extends down to the horizon. But circular timelike geodesics do not exist inside the light ring and they are unstable inside the innermost stable circular orbit (ISCO), so close to the BH the matter cannot be made of particles on circular orbits. For the same reason, the ratio of the tangential pressure to the density grows without limit at the horizon and the dominant energy condition is violated there, as was noted already in~\cite{Cardoso2022}. On the other hand, the relativistic calculations of the growth of a BH inside a halo show that the density of dark matter must vanish at a few gravitational radii~\cite{Gondolo1999,Sadeghian2013,Ferrer2017}. Therefore, a more realistic halo must have an inner edge.

Analytic solutions with an inner edge have been found recently. Shen \textit{et al.}~\cite{Shen2024} presented five models where the density vanishes inside $4\MBH$, and in~\cite{Shen2025} the inner radius was made arbitrary and it was shown that the energy conditions require the inner radius to be larger than $5\MBH/2$. Maeda \textit{et al.}~\cite{Maeda2025} constructed Einstein clusters with a spike and with the edge at the marginally stable orbit. Hassanabadi and Zare considered depleted halos of the Dehnen family, for which they studied the light ring, the shadow and the ISCO~\cite{Hassanabadi2026a}, and smoothly truncated spikes~\cite{Hassanabadi2026b}. The matter content was improved in~\cite{Xiong2026,Zhao2026}, where the radial pressure was included, and rotating solutions were obtained numerically in~\cite{Fernandes2025,Destounis2026}, in the slow rotation limit in~\cite{Datta2026}, and for the Hernquist halo in~\cite{Araujo2026}. Rotating spikes were considered in~\cite{Ferrer2017,Mitra2025}. Very recently, it was shown that a perfect fluid cannot be matched to an inner vacuum region, so that the anisotropy of the pressure is necessary, and the Einstein cluster was obtained as a particular case of a more general anisotropic equation of state~\cite{Fonseca2026}. In that paper, the speed of sound in the Einstein clusters with an inner edge and their stability against cracking were also studied. In the analytic models with the Hernquist-type density and an inner edge~\cite{Shen2025,Hassanabadi2026a}, the function $r-2m(r)$ is a cubic polynomial, and the metric is written through the roots of this polynomial. This makes the solution less convenient for further analytic work.

In this paper, we show that this complication can be avoided, and we study the properties of the new solution that are important for observations. In the presentation of the solution and of its properties, we follow the content, the order, and the structure of the paper by Cardoso \textit{et al.}~\cite{Cardoso2022}, where the solution with the matter extending to the horizon was obtained and studied: first, we derive the geometry, then we consider the matter content, the light ring and the ISCO, and after that the axial perturbations and the quasinormal modes. The structure of the paper is as follows. In Sec.~\ref{sec:solution}, we introduce a simple way to write the Einstein cluster around a BH, obtain the solution with the Hernquist-type density and an inner edge in elementary functions, and study its matter content. In Sec.~\ref{sec:orbits}, we consider the circular orbits, the epicyclic frequencies and the precession of the periapsis. Sec.~\ref{sec:shadow} is devoted to the shadow seen by observers located outside and inside the halo. In Sec.~\ref{sec:qnm}, we study the axial gravitational perturbations and calculate the quasinormal modes in the frequency and time domains. Finally, in Sec.~\ref{sec:conclusion}, we summarize the main results. Throughout the paper, we use the metric signature $(-,+,+,+)$ and the units $G=c=1$.

\section{BH in the halo with an inner edge}\label{sec:solution}

\subsection{Field equations and the solution}

In this section, we obtain the exact solution of the Einstein equations for a BH surrounded by the Einstein cluster with an inner edge. First, we write the field equations and show that for this type of matter the metric is given by one integral of a freely chosen function. Then we choose this function for the halo with the Hernquist-type density, compare the solution with the known ones, and study its matter content and the energy conditions. We consider the static, spherically symmetric spacetime
\begin{equation}\label{eq:metric}
    ds^2=-f(r)dt^2+\frac{dr^2}{1-2m(r)/r}+r^2d\Omega^2\ ,
\end{equation}
where $d\Omega^2=d\theta^2+\sin^2\theta d\phi^2$, and the matter with the energy-momentum tensor $T^{\mu}{}_{\nu}={\rm diag}(-\rho,0,P_t,P_t)$. The nonvanishing components of the Einstein tensor that we need are
\begin{eqnarray}\label{eq:Gtt}
    G^{t}{}_{t}&=&-\frac{2m'}{r^2}\ ,\\
    G^{r}{}_{r}&=&\left(1-\frac{2m}{r}\right)\frac{f'}{rf}-\frac{2m}{r^3}\ ,\label{eq:Grr}
\end{eqnarray}
where the prime denotes the derivative with respect to $r$. The $tt$ component of the Einstein equations, $G^{t}{}_{t}=-8\pi\rho$, gives the equation for the mass function, and the $rr$ component with zero radial pressure, $G^{r}{}_{r}=0$, gives the equation for $f$. Instead of the angular components, it is convenient to use the conservation law $\nabla_\mu T^{\mu}{}_{r}=0$, which for the matter with zero radial pressure reads
\begin{equation}\label{eq:cons}
    \frac{f'}{2f}\rho-\frac{2P_t}{r}=0\ .
\end{equation}
It shows that the gravitational attraction of the matter is balanced by the tangential pressure only. Thus, we arrive at the following system~\cite{Cardoso2022}:
\begin{equation}\label{eq:field}
    m'=4\pi r^2\rho ,\quad \frac{f'}{f}=\frac{2m}{r(r-2m)} ,\quad P_t=\frac{m\rho}{2(r-2m)}\ .
\end{equation}
One function, for example $m(r)$, can be chosen freely, and the difficulty is only in the integration of the second equation of~(\ref{eq:field}). For the BH of mass $\MBH$, we write the mass function in the form
\begin{equation}\label{eq:wdef}
    1-\frac{2m(r)}{r}=\frac{1-2\MBH/r}{1+w(r)}\ ,
\end{equation}
where $w(r)$ is a new function. From~(\ref{eq:wdef}) we have
\begin{equation}\label{eq:mw}
    r-2m=\frac{r-2\MBH}{1+w},\qquad 2m=\frac{2\MBH+rw}{1+w}\ ,
\end{equation}
and the second equation of~(\ref{eq:field}) becomes
\begin{equation}\label{eq:fprime}
    \frac{f'}{f}=\frac{2\MBH+rw}{r(r-2\MBH)}=\frac{2\MBH}{r(r-2\MBH)}+\frac{w}{r-2\MBH}\ .
\end{equation}
The first term is the Schwarzschild one and it gives $\ln(1-2\MBH/r)$ after the integration, while the function $w$ enters the second term linearly. The solution that is asymptotically flat, $f\to1$ at $r\to\infty$, is
\begin{equation}\label{eq:fgen}
    f=\left(1-\frac{2\MBH}{r}\right)e^{\Ups(r)},\qquad \Ups(r)=-\int_r^{\infty}\frac{w(s)\,ds}{s-2\MBH}\ .
\end{equation}
The density follows from the first equation of~(\ref{eq:field}) and the mass function $m=\MBH+(r-2\MBH)w/[2(1+w)]$ written from~(\ref{eq:mw}),
\begin{equation}\label{eq:rhogen}
    8\pi r^2\rho=\frac{w(1+w)+(r-2\MBH)w'}{(1+w)^2}\ .
\end{equation}
Eqs.~(\ref{eq:wdef})--(\ref{eq:rhogen}) give an Einstein cluster around a BH for any function $w(r)$, and the metric function is obtained by the single integration of $w$. If $w\geq0$, the only horizon is at $r=2\MBH$. For a halo with small compactness, $w\approx 2m_{\rm h}(r)/r$, where $m_{\rm h}$ is the mass of the halo inside the radius $r$. Since the integral in~(\ref{eq:fgen}) is linear in $w$, one can find functions $w$ with the desired density profile for which $\Ups$ is elementary.

Now we choose
\begin{equation}\label{eq:w}
    w(r)=\frac{2M(r-\rin)^2}{r(r+a)^2}\quad {\rm for}\ r\geq \rin\ ,
\end{equation}
and $w=0$ for $r<\rin$, where $M$ is the mass of the halo, $a$ is its length scale and $\rin\geq2\MBH$ is its inner edge. For $\rin=0$ the function~(\ref{eq:w}) is $2m_{\rm h}/r$ of the Hernquist model, $m_{\rm h}=Mr^2/(r+a)^2$~\cite{Hernquist1990}. To calculate the integral in~(\ref{eq:fgen}), we decompose the integrand into partial fractions,
\begin{eqnarray}\label{eq:pf}
    \frac{(s-\rin)^2}{s(s-2\MBH)(s+a)^2}&=&\frac{A}{s-2\MBH}+\frac{B}{s}\nonumber\\
    &&+\frac{C}{s+a}+\frac{E}{(s+a)^2}\ .
\end{eqnarray}
The constants $A$, $B$ and $E$ are found by multiplying~(\ref{eq:pf}) by the corresponding denominator and taking $s=2\MBH$, $s=0$, and $s=-a$, respectively, and $C=-A-B$ because the left-hand side decreases as $1/s^2$ at large $s$. Due to the last relation, the logarithms are combined in such a way that $\Ups$ vanishes at infinity, and for $r\geq \rin$, we find
\begin{equation}\label{eq:ups}
    \Ups=2M\left[A\ln\frac{r-2\MBH}{r+a}+B\ln\frac{r}{r+a}-\frac{E}{r+a}\right]\ ,
\end{equation}
with the constants
\begin{eqnarray}\label{eq:coef}
    &&A=\frac{(\rin-2\MBH)^2}{2\MBH(a+2\MBH)^2}\ ,\nonumber\\ 
    &&B=-\frac{\rin^2}{2\MBH a^2}\ ,\\
    &&E=\frac{(a+\rin)^2}{a(a+2\MBH)}\ .\nonumber
\end{eqnarray}
The mass function is
\begin{equation}\label{eq:m}
    m(r)=\MBH+\frac{M(r-2\MBH)(r-\rin)^2}{r(r+a)^2+2M(r-\rin)^2}\ ,
\end{equation}
and the density is
\begin{eqnarray}\label{eq:rho}
    8\pi r^2\rho&=&\frac{w}{(1+w)^2}\Big[1+w\nonumber\\
    &&+(r-2\MBH)\Big(\frac{2}{r-\rin}-\frac{1}{r}-\frac{2}{r+a}\Big)\Big]\ .
\end{eqnarray}
Inside the edge, there is no matter. There $m=\MBH$ and
\begin{equation}\label{eq:gap}
    f=e^{\Ups_0}\left(1-\frac{2\MBH}{r}\right),\qquad 2\MBH<r\leq \rin\ ,
\end{equation}
where $\Ups_0\equiv\Ups(\rin)$,
\begin{eqnarray}\label{eq:ups0}
    \Ups_0&=&\frac{M}{\MBH}\bigg[\frac{(\rin-2\MBH)^2}{(a+2\MBH)^2}\ln\frac{\rin-2\MBH}{\rin+a}\nonumber\\
    &&-\frac{\rin^2}{a^2}\ln\frac{\rin}{\rin+a}\bigg]-\frac{2M(a+\rin)}{a(a+2\MBH)}\ .
\end{eqnarray}
The functions $f$, $f'$, $m$ and $m'$ are continuous at $r=\rin$. The solution~(\ref{eq:metric}), (\ref{eq:ups})--(\ref{eq:ups0}) is the main result of this paper. It is asymptotically flat, $\Ups\to0$ at $r\to\infty$, and its ADM mass is $\MBH+M$. In contrast to the solution of~\cite{Cardoso2022}, there are no values of the parameters for which additional horizons or singularities appear outside $r=2\MBH$, because $1+w>0$. For a large halo, $a\gg \rin$, we expand~(\ref{eq:ups0}) in powers of $1/a$ and keep the terms up to the second order. Then the constant~(\ref{eq:ups0}) takes the form
\begin{eqnarray}\label{eq:ups0ser}
    \Ups_0&\approx&-\frac{2M}{a}+\frac{M}{\MBH a^2}\Big[(\rin-2\MBH)^2\ln\frac{\rin-2\MBH}{a}\nonumber\\
    &&-\rin^2\ln\frac{\rin}{a}-2\MBH(\rin-2\MBH)\Big]\ .
\end{eqnarray}

If the edge is put at the horizon, $\rin=2\MBH$, then $A=0$ and the solution is valid in the whole exterior region,
\begin{equation}\label{eq:special}
    \Ups=-\frac{2M}{a^2}\left[\frac{a(a+2\MBH)}{r+a}+2\MBH\ln\frac{r}{r+a}\right]\ .
\end{equation}
This is a counterpart of the solution of~\cite{Cardoso2022}: the horizon is regular, the density vanishes at the horizon, and the inverse tangent is replaced by the logarithm. Models where the matter reaches the horizon were studied recently in~\cite{Sadeghi2026}. Below we consider the case with the edge outside the horizon.

\begin{table*}[t]
\caption{\label{tab:models} Mass functions of the Einstein clusters with the Hernquist-type density around the Schwarzschild BH. In all cases $m=\MBH$ inside the inner edge and the mass of the halo is $M$.}
\begin{ruledtabular}
\begin{tabular}{lccc}
Solution & $m(r)-\MBH$ & Inner edge & Metric function is written through \\
\hline
Cardoso \textit{et al.}~\cite{Cardoso2022} & $\dfrac{M(r-2\MBH)^2}{(r+a)^2}$ & $2\MBH$ & inverse tangent \\[3mm]
Shen, Wang, and Yin~\cite{Shen2025} & $\dfrac{M(r-\rin)^2}{(r+a)^2}$ & arbitrary $\rin$ & roots of a cubic polynomial \\[3mm]
Present solution & $\dfrac{M(r-2\MBH)(r-\rin)^2}{r(r+a)^2+2M(r-\rin)^2}$ & arbitrary $\rin$ & logarithms and rational functions \\
\end{tabular}
\end{ruledtabular}
\end{table*}

Let us compare our solution with the known solutions of the same type. Their mass functions are collected in Table~\ref{tab:models}. The solution of Shen, Wang, and Yin~\cite{Shen2025} is the direct generalization of the solution of Cardoso \textit{et al.}~\cite{Cardoso2022}: for $\rin=2\MBH$ it reduces to the latter exactly. The same mass function is obtained in the Hernquist case of the depleted Dehnen halos of~\cite{Hassanabadi2026a}. Our solution is not a generalization of these solutions in the strict sense, but their modification. Indeed, the mass function~(\ref{eq:m}) can be written as
\begin{equation}\label{eq:relSWY}
    m-\MBH=\frac{1-2\MBH/r}{1+w}\,\frac{M(r-\rin)^2}{(r+a)^2}\ ,
\end{equation}
i.e., it differs from the mass function of~\cite{Shen2025} by the factor $(1-2\MBH/r)/(1+w)$. This factor is the price for the elementary form of the metric. It is close to unity for $r\gg\MBH$ and $M/a\ll1$, so that for a halo of small compactness, the two solutions coincide far from the BH and have the same inner edge, the same cusp, and the same total mass. They differ in two respects. First, near the edge, the density of our halo is smaller: the ratio of the two densities is equal to $1-2\MBH/\rin$ at $r\to\rin$ ($2/3$ for $\rin=6\MBH$) and tends to unity with increasing the distance. For example, for $M=10\MBH$ and $a=10^3\MBH$ it is $0.84$ at $r=10\MBH$ and $0.99$ at $r=100\MBH$. Second, for $\MBH\to0$ and $\rin\to0$ the solutions of~\cite{Cardoso2022,Shen2025} reduce to the exact Hernquist mass function $Mr^2/(r+a)^2$, while ours reduces to $Mr^2/[(r+a)^2+2Mr]$, which coincides with it only in the first order in $M/a$. For this reason, we call the density of our solution the Hernquist-type one. Similarly, for $\rin=2\MBH$, our solution~(\ref{eq:special}) does not coincide with the solution of~\cite{Cardoso2022}, although it has the same properties. The quantitative comparison of the redshift and of the quasinormal modes in these solutions is given in Sec.~\ref{sec:qnm}.

\subsection{Matter content and energy conditions}

\begin{figure*}[t]
\includegraphics[width=0.49\textwidth]{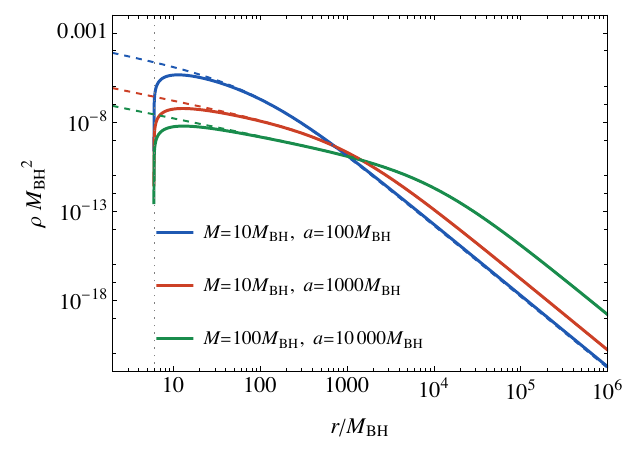}
\includegraphics[width=0.49\textwidth]{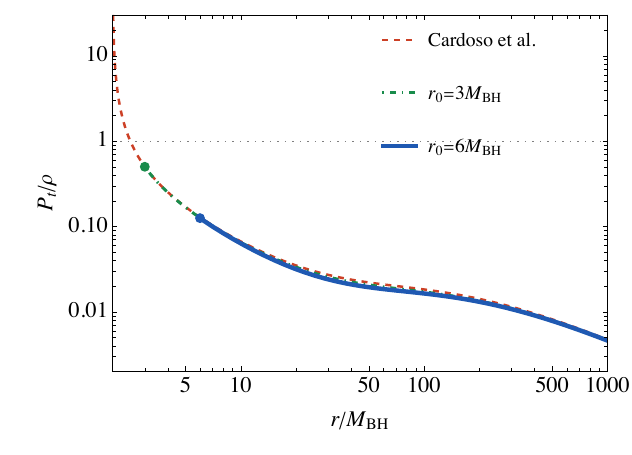}
\caption{\label{fig:matter} Left: density of the halo with the inner edge at $\rin=6\MBH$ (solid curves) and the Hernquist profile with the same $M$ and $a$ (dashed curves). The vertical dotted line shows the edge. Right: ratio of the tangential pressure to the density for $M=10\MBH$, $a=100\MBH$. For the solution of Cardoso \textit{et al.}~\cite{Cardoso2022} (dashed), the matter reaches the horizon and the ratio diverges there. For the present solution, the ratio starts from $1/2$ at the edge $\rin=3\MBH$ (dot-dashed) and from $1/8$ at the edge $\rin=6\MBH$ (solid). The dominant energy condition requires $P_t/\rho\leq1$ (dotted line).}
\end{figure*}

For $\rin\geq2\MBH$, the expression in the square brackets of~(\ref{eq:rho}) is larger than $w$, because $(r-2\MBH)/(r-\rin)\geq1$, $(r-2\MBH)/r<1$ and $(r-2\MBH)/(r+a)<1$. Therefore, the density is positive everywhere in the halo, for any $M$ and $a$. Near the edge, it grows linearly, $\rho\approx M(\rin-2\MBH)(r-\rin)/[2\pi \rin^3(a+\rin)^2]$. In the region $\rin\ll r\ll a$, it has the cusp of the Hernquist model, $\rho\approx M/(2\pi a^2 r)$, and at large distances, $\rho\approx M(a+\rin+\MBH+M)/(2\pi r^4)$. The density is shown in the left panel of Fig.~\ref{fig:matter}.

Now let us consider the energy conditions. For the anisotropic fluid with the energy-momentum tensor $T^{\mu}{}_{\nu}={\rm diag}(-\rho,P_r,P_t,P_t)$, they read as follows: 
\begin{itemize}
    \item the null energy condition (NEC) requires $\rho+P_r\geq0$ and $\rho+P_t\geq0$;
    \item the weak energy condition (WEC) requires the NEC and $\rho\geq0$;
    \item the strong energy condition (SEC) requires the NEC and $\rho+P_r+2P_t\geq0$;
    \item the dominant energy condition (DEC) requires $\rho\geq|P_r|$ and $\rho\geq|P_t|$.
\end{itemize}
In our case, $P_r=0$, and from the last equation of~(\ref{eq:field}), the tangential pressure is positive and
\begin{equation}\label{eq:ratio}
    \frac{P_t}{\rho}=\frac{m}{2(r-2m)}\ .
\end{equation}
With this ratio, the combinations that enter the energy conditions take the form
\begin{eqnarray}\label{eq:ec}
    \rho+P_t&=&\rho\,\frac{2r-3m}{2(r-2m)}\ ,\nonumber\\
    \rho+2P_t&=&\rho\,\frac{r-m}{r-2m}\ ,\nonumber\\
    \rho-P_t&=&\rho\,\frac{2r-5m}{2(r-2m)}\ .
\end{eqnarray}
Since $\rho>0$ and $r>2m$ everywhere outside the horizon, the first two expressions are positive. Therefore, the NEC, WEC, and SEC are satisfied in the whole halo for any values of the parameters. The only nontrivial condition is the DEC, which according to the last expression of~(\ref{eq:ec}) is equivalent to $r\geq5m/2$, i.e., the compactness must satisfy $2m/r\leq4/5$. At the edge $m=\MBH$, so that the DEC requires
\begin{equation}\label{eq:decedge}
    \rin\geq\frac{5}{2}\MBH\ ,
\end{equation}
in agreement with~\cite{Shen2025}. For matter with a nonzero radial pressure, this bound was generalized in~\cite{Fonseca2026}. Inside the halo, we use~(\ref{eq:wdef}) and write the condition $2m/r\leq4/5$ as $w\leq4-10\MBH/r$. The right-hand side of this inequality increases with $r$, and the function~(\ref{eq:w}) satisfies $w<2Mr/(r+a)^2\leq M/(2a)$. Hence the DEC is satisfied in the whole halo if
\begin{equation}\label{eq:decsuff}
    \frac{M}{a}\leq8-\frac{20\MBH}{\rin}\ ,
\end{equation}
which is a sufficient condition. For $\rin=6\MBH$, it gives $M/a\leq14/3$, which is far above the compactness of the galactic halos. Thus, for $\rin\geq5\MBH/2$ and for all astrophysically relevant halos all energy conditions are satisfied.

The ratio~(\ref{eq:ratio}) has a simple physical meaning. The velocity of a particle on the circular orbit measured by a static observer is $v^2=rf'/(2f)=m/(r-2m)$, so that $P_t=\rho v^2/2$. This is the kinetic pressure of the particles that move with the velocity $v$ in all tangential directions. For timelike orbits, $v<1$, which corresponds to $r>3m$, and in the region where the cluster can exist we always have $P_t/\rho<1/2$. Consequently, the DEC can be violated only in the region $2m<r<5m/2$, which is located inside the light ring, where there are no circular orbits at all. This is exactly what happens in the solution with the matter at the horizon \cite{Cardoso2022}: the ratio $P_t/\rho$ diverges at $r\to2\MBH$, because the particles would have to move faster than light. We note also that the trace of the energy-momentum tensor, $T=-\rho+2P_t=-\rho(r-3m)/(r-2m)$, is negative for $r>3m$, as it must be for the matter that consists of massive particles.

The ratio~(\ref{eq:ratio}) is shown in the right panel of Fig.~\ref{fig:matter}. One can see from the figure that the ratio is the largest at the edge, where it is equal to $\MBH/[2(\rin-2\MBH)]$, i.e., $1$, $1/2$, and $1/8$ for $\rin=5\MBH/2$, $3\MBH$, and $6\MBH$, respectively, and that it decreases with the distance. At large distances, $P_t/\rho\approx m(r)/(2r)\ll1$ and the matter behaves as dust. The position of the edge must also be consistent with the nature of the matter, namely, the particles of the cluster must move on stable circular orbits. This condition is considered in the next section.

Finally, let us consider the speed of sound in the halo. Since the radial pressure is zero, only the tangential speed of sound, $c_t$, must be considered. According to the last equation of~(\ref{eq:field}), the tangential pressure depends not only on the density but also on the mass function, i.e., the matter is not barotropic. Therefore, the expression $P_t'/\rho'$, which diverges at the maximum of the density, is not a proper definition of $c_t^2$. In~\cite{Fonseca2026}, it was proposed to perturb the density homogeneously, so that the perturbation of the mass function is $\delta m=(4\pi/3)(r^3-\rin^3)\delta\rho$. Then, from $\delta P_t=(\partial P_t/\partial\rho)\delta\rho+(\partial P_t/\partial m)\delta m$ one finds~\cite{Fonseca2026}
\begin{equation}\label{eq:ct}
    c_t^2\equiv\frac{\delta P_t}{\delta\rho}=\frac{1}{r-2m}\left[\frac{m}{2}+\frac{2\pi\rho\left(r^3-\rin^3\right)}{3\left(1-2m/r\right)}\right] ,
\end{equation}
which is regular everywhere in the halo. At the edge, the density vanishes and $m=\MBH$, so that 
\begin{eqnarray}
    c_t^2(\rin)=\frac{\MBH}{2(\rin-2\MBH)}\ ,
\end{eqnarray}
which coincides with the value of the ratio~(\ref{eq:ratio}) at the edge. Hence the condition $c_t\leq1$ at the edge gives again the bound~(\ref{eq:decedge}), and for $\rin\geq6\MBH$, we have $c_t^2(\rin)\leq1/8$. Far from the BH, for $r\gg\rin$ and small $M/a$, the expression~(\ref{eq:ct}) with the functions~(\ref{eq:m}) and~(\ref{eq:rho}) takes the form
\begin{equation}\label{eq:ctapp}
    c_t^2\approx\frac{\MBH}{2r}+\frac{Mr(5a+3r)}{6(r+a)^3} ,
\end{equation}
where the second term has the maximum $\approx0.17M/a$ at $r\approx0.79a$. We have calculated~(\ref{eq:ct}) numerically for $\rin=6\MBH$ and for all values of $M$ and $a$ given in Tab.~\ref{tab:qnm}. In all these cases, the largest value of $c_t^2$ is reached at the edge and it is equal to $1/8$, i.e., $c_t\leq0.354$. For $M/a=0.1$ and $a\geq10^3\MBH$, there is also a local maximum at $r\approx(0.75-0.79)a$ with $c_t^2\approx0.017-0.018$, in agreement with~(\ref{eq:ctapp}). This local maximum becomes larger than the value at the edge only for $M/a\gtrsim0.7$, and it reaches unity only for $M/a\approx4$ (for $\rin=6\MBH$ and $10^2\MBH\leq a\leq10^4\MBH$). Thus, in the present solution with $\rin\geq6\MBH$, the sound is subluminal for all astrophysically relevant halos. We note that for the mass function of~\cite{Shen2025} with $\rin=3\MBH$ the speed of sound~(\ref{eq:ct}) becomes superluminal at smaller compactness, $M/a\approx1.3-1.4$, which is slightly below the value at which the new light rings appear~\cite{Fonseca2026}.

On the other hand, there is a restriction that cannot be removed by the choice of the parameters. According to the criterion of~\cite{Herrera1992,Abreu2007}, an anisotropic configuration can be unstable against cracking in the regions where $\delta(P_t-P_r)/\delta\rho>0$. For the Einstein cluster, this quantity is equal to $c_t^2$, which is positive everywhere. Consequently, as it was pointed out in~\cite{Fonseca2026}, the Einstein clusters with an inner edge are potentially unstable against cracking. This conclusion is valid for the present solution as well as for the solution of~\cite{Shen2025}. We note that cracking indicates only a tendency to the instability and it depends on the way the matter is perturbed, while the answer to the question whether the configuration is really unstable requires the study of its radial perturbations~\cite{Fonseca2026}, which is beyond the scope of this paper.

\section{Circular orbits}\label{sec:orbits}

\subsection{Light ring and ISCO}

In this section, we study the circular geodesics of the spacetime~(\ref{eq:metric}). The symmetries of the spacetime lead to the conservation of the energy $\mathcal{E}=f\,dt/d\tau$ and the angular momentum $\mathcal{L}=r^2d\phi/d\tau$ of a particle, and for the motion in the equatorial plane, the radial equation takes the form
\begin{equation}\label{eq:radial}
    \left(\frac{dr}{d\tau}\right)^2=\left(1-\frac{2m}{r}\right)\mathcal{R}(r)\ ,
\end{equation}
with
\begin{eqnarray}\label{eq:R}
    \mathcal{R}(r)=\frac{\mathcal{E}^2}{f}-\epsilon-\frac{\mathcal{L}^2}{r^2}\ ,
\end{eqnarray}
where $\epsilon=1$ for massive particles and $\epsilon=0$ for photons. On the circular orbit, the particle has zero radial velocity and acceleration that lead the function $\mathcal{R}(r)$ and its derivative vanish. These two conditions give for a massive particle
\begin{equation}\label{eq:ELf}
    \mathcal{E}^2=\frac{2f^2}{2f-rf'},\qquad \mathcal{L}^2=\frac{r^3f'}{2f-rf'} ,
\end{equation}
and the angular velocity measured by a distant observer is $\Omega=d\phi/dt$, i.e., $\Omega^2=f'/(2r)$. Now we use the second equation of~(\ref{eq:field}) and find
\begin{equation}\label{eq:EL}
    \mathcal{E}^2=\frac{f(r-2m)}{r-3m},\quad \mathcal{L}^2=\frac{r^2m}{r-3m},\quad \Omega^2=\frac{fm}{r^2(r-2m)} .
\end{equation}
Such orbits exist if $r>3m(r)$, and the light ring is located at $r=3m(r)$, where the energy and the angular momentum diverge. The orbits are stable if the angular momentum increases with the radius. From~(\ref{eq:EL}), we have
\begin{equation}\label{eq:dL}
    \frac{d\mathcal{L}^2}{dr}=\frac{r\left[r^2m'+m(r-6m)\right]}{(r-3m)^2} ,
\end{equation}
so that the condition of the stability is
\begin{equation}\label{eq:stab}
    r^2m'+m(r-6m)>0 .
\end{equation}
At the edge of our halo, $m=\MBH$ and $m'=0$, and the condition~(\ref{eq:stab}) gives $\rin\geq6\MBH$. Thus, a halo with continuous density that is made of particles on stable circular orbits must start at the ISCO of the central BH or outside it. In the models of~\cite{Maeda2025}, the innermost stable orbit depends on the environment and lies between $3\MBH$ and $6\MBH$. The term with $m'$ in~(\ref{eq:stab}) shows that this is possible only if the density does not vanish at the edge. We have checked numerically that for $\rin=6\MBH$, the conditions $r>3m$ and~(\ref{eq:stab}) are satisfied at all radii of the halo for all values of $M$ and $a$ considered in this paper. Below we set $\rin=6\MBH$, if not stated otherwise.

The metric in the region between the horizon and the edge is given by~(\ref{eq:gap}). It is the Schwarzschild metric written with the time $\tilde{t}=e^{\Ups_0/2}t$. A similar property of the halos with an inner edge was noted in~\cite{Hassanabadi2026a}. Therefore, all the phenomena that take place in this region are the same as in the Schwarzschild spacetime, but all frequencies measured by a distant observer are multiplied by the constant factor $e^{\Ups_0/2}<1$. This is the gravitational redshift produced by the halo. In particular, the light ring is located exactly at $r=3\MBH$ and the ISCO at $r=6\MBH$, and from~(\ref{eq:EL}), we have
\begin{eqnarray}\label{eq:LR}
    &&\Omega_{\rm LR}=\lambda=\frac{e^{\Ups_0/2}}{3\sqrt{3}\MBH},\quad b_{c}=3\sqrt{3}\MBH\, e^{-\Ups_0/2},\\
    &&\Omega_{\rm ISCO}=\frac{e^{\Ups_0/2}}{6\sqrt{6}\MBH},\qquad \mathcal{E}_{\rm ISCO}=\frac{2\sqrt{2}}{3}e^{\Ups_0/2},\label{eq:ISCO}
\end{eqnarray}
where $\Omega_{\rm LR}$ is the angular velocity of the light ring, $\lambda$ is its Lyapunov exponent \cite{Cardoso2009}, and $b_c=\mathcal{L}/\mathcal{E}$ is the critical impact parameter of photons. The latter is found from~(\ref{eq:radial}) with $\epsilon=0$: the photon is on the light ring if $b^2=r^2/f$ at $r=3\MBH$, where $f=e^{\Ups_0}/3$. These expressions are exact, while in the solution of~\cite{Cardoso2022} the corresponding quantities are known as series in $1/a$. With~(\ref{eq:ups0ser}), we have $e^{\Ups_0/2}\approx1-M/a+M^2/(2a^2)$ plus the terms of the order of $M\MBH\ln(a/\MBH)/a^2$. The first two terms coincide with the ones of~\cite{Cardoso2022}, where, for example, $3\sqrt{3}\MBH\Omega_{\rm LR}\approx1-M/a+M(M+18\MBH)/(6a^2)$. The difference appears in the second order and it reflects the different distributions of the matter near the BH. Moreover, in the solution of~\cite{Cardoso2022}, the matter is present at the light ring and at the ISCO and shifts them, $r_{\rm LR}\approx3\MBH(1+M\MBH/a^2)$ and $r_{\rm ISCO}\approx6\MBH(1-32M\MBH/a^2)$, while in the solution with the edge at $\rin\geq6\MBH$ they are exactly at $3\MBH$ and $6\MBH$. For example, for $M=10\MBH$ and $a=1000\MBH$, the exact value is $e^{\Ups_0/2}=0.990487$ and Eq.~(\ref{eq:ups0ser}) gives $0.990485$. Since $r>3m$ in the halo, there are no other light rings. The binding energy of the particle on the ISCO, $1-\mathcal{E}_{\rm ISCO}$, is larger than in the Schwarzschild spacetime: the particle that comes from infinity releases also the energy that it gains in the gravitational field of the halo.

\subsection{Epicyclic frequencies and precession of the periapsis}

If a particle on a stable circular orbit is slightly perturbed, it oscillates around the orbit with the radial and vertical epicyclic frequencies. Because of the spherical symmetry the vertical frequency coincides with $\Omega$. To find the radial frequency, we introduce the small deviation $\xi$ to the radius of the circular orbit of the particle $r_c$ as $r=r_c+\xi$. Differentiating~(\ref{eq:radial}) with respect to $\tau$ and keeping the terms linear in $\xi$, we obtain the equation of the harmonic oscillator,
\begin{equation}\label{eq:osc}
    \frac{d^2\xi}{d\tau^2}=\frac{1}{2}\left(1-\frac{2m}{r}\right)\mathcal{R}''\,\xi ,
\end{equation}
where $\mathcal{R}''$ is the second derivative of $\mathcal{R}(r)$ with respect to $r$ and all functions are taken at $r=r_c$. For a stable orbit, $\mathcal{R}''<0$. Passing to the time of a distant observer with $dt/d\tau=\mathcal{E}/f$ and using~(\ref{eq:ELf}), we find
\begin{equation}\label{eq:wrf}
    \omega_r^2=\left(1-\frac{2m}{r}\right)\left[\frac{f''}{2}-\frac{f'^2}{f}+\frac{3f'}{2r}\right] .
\end{equation}
In the Schwarzschild spacetime, this expression gives the well-known result $\omega_r^2=\MBH(r-6\MBH)/r^4$. Finally, we express $f'$ and $f''$ through the mass function with the help of the second equation of~(\ref{eq:field}), and the ratio of the frequencies takes a very simple form,
\begin{equation}\label{eq:wr}
    \frac{\omega_r^2}{\Omega^2}=1-\frac{6m}{r}+\frac{rm'}{m} ,
\end{equation}
which is valid for any Einstein cluster. The numerator of this ratio is the left-hand side of the stability condition~(\ref{eq:stab}), as it must be. In the region $r<\rin$, we have $\omega_r^2/\Omega^2=1-6\MBH/r$, and both frequencies are the Schwarzschild ones multiplied by $e^{\Ups_0/2}$. Therefore, the ratio of the frequencies, which is used in the resonance models of the quasiperiodic oscillations~\cite{Stuchlik2021}, is not changed by the halo, and the halo only rescales the mass of the BH that is found from the observed frequencies by the factor $e^{-\Ups_0/2}$.

\begin{figure}[t]
\includegraphics[width=0.49\textwidth]{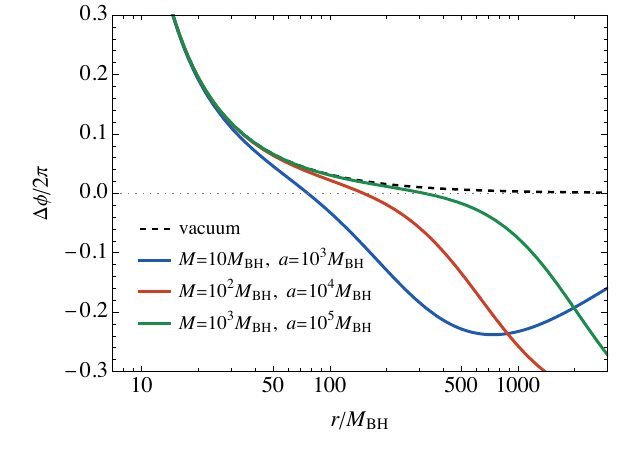}
\caption{\label{fig:prec} Precession of the periapsis per revolution~(\ref{eq:prec}) of nearly circular orbits as a function of the radius of the orbit for the Schwarzschild BH (dashed) and for the BH in the halos with $M/a=0.01$ and $\rin=6\MBH$ (solid). The precession vanishes at the radius $r_p$ and it is retrograde at larger radii.}
\end{figure}

Inside the halo, the last term of~(\ref{eq:wr}) is positive and it increases the radial frequency. The periapsis of a nearly circular orbit is shifted in one revolution by the angle
\begin{equation}\label{eq:prec}
    \Delta\phi=2\pi\left(\frac{\Omega}{\omega_r}-1\right) ,
\end{equation}
which is shown in Fig.~\ref{fig:prec}. Close to the BH the precession is prograde, as in the Schwarzschild spacetime. The mass of the halo inside the orbit decreases it, and at the radius $r_p$ determined by the equation
\begin{equation}\label{eq:rp}
    r_p^2m'(r_p)=6m^2(r_p)
\end{equation}
the precession vanishes. At larger radii, the precession is retrograde, which is the well-known Newtonian effect of an extended mass. If $r_p$ is in the region of the cusp, $\rin\ll r_p\ll a$, where $m\approx\MBH$ and $m'\approx2Mr/a^2$, then Eq.~(\ref{eq:rp}) gives
\begin{equation}\label{eq:rpapp}
    r_p\approx\left(\frac{3\MBH^2a^2}{M}\right)^{1/3} .
\end{equation}
For example, for $M=100\MBH$ and $a=10^4\MBH$ the solution of~(\ref{eq:rp}) is $r_p=150.7\MBH$ and Eq.~(\ref{eq:rpapp}) gives $144.2\MBH$, and for $M=10^3\MBH$ and $a=10^5\MBH$ these values are $316.0\MBH$ and $310.7\MBH$. To have an idea about the scale of this effect, let us take the values $\MBH=4.3\times10^6M_\odot$, $M=10^{12}M_\odot$ and $a=20$~kpc as an illustration for the Milky Way. Then $M/a\approx2.4\times10^{-6}$, $a/\MBH\approx10^{11}$ and $r_p\approx5\times10^5\MBH\approx0.1$~pc. The star S2 moves much closer to the BH, at the distances of the order of $10^4\MBH$, where the last term of~(\ref{eq:wr}) is smaller than the second one by about four orders of magnitude. This is consistent with the fact that the observed precession of S2 agrees with the Schwarzschild one~\cite{GRAVITY2020}. We note that the orbit of S2 is highly eccentric and Eq.~(\ref{eq:prec}) gives only the order of magnitude for it.

\section{Shadow}\label{sec:shadow}

In this section, we study the shadow of the BH. The photons that reach the observer from the vicinity of the light ring have the critical impact parameter $b_c$ given in~(\ref{eq:LR}). For a distant observer, $b_c$ is the radius of the shadow~\cite{Synge1966,Perlick2022}. Thus, for the observer located far outside the halo, the shadow is larger than the Schwarzschild one by the factor $e^{-\Ups_0/2}\approx1+M/a$.

\begin{figure}[t]
\includegraphics[width=0.49\textwidth]{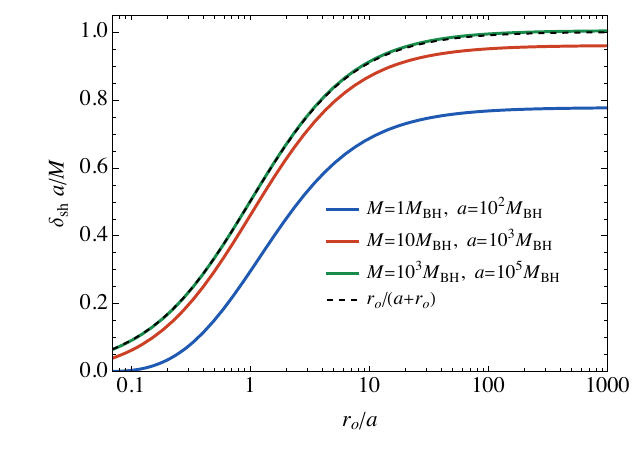}
\caption{\label{fig:shadow} Relative enlargement of the shadow~(\ref{eq:dsh}), divided by the compactness $M/a$, as a function of the position of the observer for the halos with $M/a=0.01$ and $\rin=6\MBH$ (solid curves). The dashed curve is the approximation~(\ref{eq:dshapp}), which becomes accurate for large $a/\MBH$.}
\end{figure}

However, in reality, the observer can be located inside the halo, as we are in the case of the BH in the center of our Galaxy. Let us consider a static observer at the radius $r_o$. In his local frame, the photon has the energy $\mathcal{E}/\sqrt{f(r_o)}$ and the azimuthal component of the momentum $\mathcal{L}/r_o$. Their ratio is the sine of the angle between the direction of the photon and the radial direction, $\sin\alpha=b\sqrt{f(r_o)}/r_o$. The boundary of the shadow corresponds to the photons with $b=b_c$, therefore, the angular radius of the shadow $\alpha_{\rm sh}$ is given by~\cite{Synge1966,Perlick2022}
\begin{equation}\label{eq:alpha}
\sin\alpha_{\rm sh}=\frac{b_c\sqrt{f(r_o)}}{r_o} .
\end{equation}
If the observer is located between the horizon and the edge, $r_o\leq\rin$, the factors $e^{\pm\Ups_0/2}$ in~(\ref{eq:alpha}) cancel each other and the shadow is exactly the same as in the Schwarzschild spacetime. For the observer inside the halo, $r_o>\rin$, with~(\ref{eq:fgen}) and~(\ref{eq:LR}), we find
\begin{equation}\label{eq:alpha2}
\sin\alpha_{\rm sh}=\frac{3\sqrt{3}\MBH}{r_o}\sqrt{1-\frac{2\MBH}{r_o}}\;e^{[\Ups(r_o)-\Ups_0]/2} ,
\end{equation}
where $\Ups(r_o)$ is given by~(\ref{eq:ups}). Therefore, in comparison with the Schwarzschild BH of the same mass $\MBH$ seen from the same radius, the shadow is larger by the fraction
\begin{equation}\label{eq:dsh}
\delta_{\rm sh}=e^{[\Ups(r_o)-\Ups_0]/2}-1 .
\end{equation}
Only the matter between the edge and the observer contributes to this quantity. For $r_o\gg\rin$, one has $\Ups(r)\approx-2M/(r+a)$ and
\begin{equation}\label{eq:dshapp}
\delta_{\rm sh}\approx\frac{Mr_o}{a(a+r_o)} .
\end{equation}
The dependence of $\delta_{\rm sh}$ on the position of the observer is shown in Fig.~\ref{fig:shadow}. One can see from the figure that the shadow grows monotonically with the distance of the observer and tends to the value $e^{-\Ups_0/2}-1$ at infinity, which is close to $M/a$ for $a\gg\rin$. For the observer at $r_o=a$, the effect is two times smaller, and for $r_o\ll a$, it is negligible. For the values of the Milky Way given above and $r_o=8.2$~kpc, Eq.~(\ref{eq:dsh}) gives $\delta_{\rm sh}=7.0\times10^{-7}$, while for the distant observer, it would be $2.4\times10^{-6}$.

When the size of the shadow is compared with observations, one must take into account that how the mass of the BH is measured. Let us assume that the same observer determines the mass from the angular velocity $\Omega_o$ of a star that moves on a circular orbit of the radius $r_s$, $\rin\ll r_s\ll r_o$, as $M_{\rm dyn}=\Omega_o^2r_s^3$. The observer measures the time with his own clock, $d\tau_o=\sqrt{f(r_o)}dt$, so that $\Omega_o^2=\Omega^2/f(r_o)$, and from~(\ref{eq:EL}) we have $M_{\rm dyn}=f(r_s)m(r_s)r_s/[(r_s-2m(r_s))f(r_o)]$. For $r_s\gg\MBH$, this gives
\begin{equation}\label{eq:mdyn}
    M_{\rm dyn}\approx m(r_s)\,e^{\Ups(r_s)-\Ups(r_o)} .
\end{equation}
Then, the deviation of the shadow from the Schwarzschild shadow of the mass $M_{\rm dyn}$ is
\begin{eqnarray}\label{eq:ddyn}
    \delta_{\rm dyn}&=&\frac{\MBH}{M_{\rm dyn}}e^{[\Ups(r_o)-\Ups_0]/2}-1\nonumber\\
    &\approx&\frac{3Mr_o}{a(a+r_o)}-\frac{m(r_s)-\MBH}{\MBH} ,
\end{eqnarray}
where in the last expression we used $\Ups(r_s)\approx\Ups_0$ for $r_s\ll a$, the approximation $\Ups(r_o)-\Ups_0\approx2Mr_o/[a(a+r_o)]$ and kept only the terms linear in the small quantities. Indeed, from~(\ref{eq:mdyn}), the exponent in the first line of~(\ref{eq:ddyn}) becomes $\frac{3}{2}[\Ups(r_o)-\Ups_0]$. The first term is three times larger than~(\ref{eq:dshapp}), because the halo slows down the clock of the star with respect to the clock of the observer, and the second term is the mass of the halo inside the orbit of the star. The EHT observations give for the fractional deviation of the shadow of Sgr~A* from the Schwarzschild one $\delta=-0.08^{+0.09}_{-0.09}$ and $\delta=-0.04^{+0.09}_{-0.10}$ for the two mass measurements~\cite{EHT2022}, and $\delta=-0.01\pm0.17$ for M87*~\cite{Psaltis2020}. If we neglect the second term of~(\ref{eq:ddyn}) and use the upper values $\delta\leq0.05$ for Sgr~A* and $\delta\leq0.16$ for M87*, where the observer is far outside the halo, we obtain only the weak bounds $Mr_o/[a(a+r_o)]\lesssim0.02$ and $M/a\lesssim0.05$, respectively. They are several orders of magnitude above the values expected for the galaxies, $M/a\lesssim10^{-4}$~\cite{Cardoso2022}. Thus, the present observations of the shadow cannot see the galactic halo, in agreement with~\cite{Xavier2023}. We stress that these estimates are only illustrative, since in reality the masses of these BHs are determined in a more complicated way.

\section{Axial gravitational perturbations}\label{sec:qnm}

\subsection{Master equation and the method}

The axial gravitational perturbations of the spacetime~(\ref{eq:metric}) with the matter in the form of the Einstein cluster are described by the equation~\cite{Cardoso2022}
\begin{equation}\label{eq:master}
    \frac{d^2\psi}{dr_*^2}+\left(\omega^2-V\right)\psi=0,\qquad \frac{dr}{dr_*}=\sqrt{f\left(1-\frac{2m}{r}\right)} ,
\end{equation}
with the effective potential
\begin{equation}\label{eq:V}
    V=f\left[\frac{\ell(\ell+1)}{r^2}-\frac{6m}{r^3}+\frac{m'}{r^2}\right] ,
\end{equation}
which has the same form as the potential of the axial perturbations of stars~\cite{Chandrasekhar1991}. In vacuum, it reduces to the Regge-Wheeler potential~\cite{Regge1957}. The quasinormal modes are the solutions of~(\ref{eq:master}) that are purely ingoing at the horizon and purely outgoing at infinity~\cite{Kokkotas1999,Berti2009,Konoplya2011}.

In the region $r\leq \rin$, Eq.~(\ref{eq:master}) is the Regge-Wheeler equation with the frequency $\tilde{\omega}=e^{-\Ups_0/2}\omega$. The peak of the potential is located in this region. Therefore, if the potential at $r>\rin$ were the continuation of the same Regge-Wheeler potential, the quasinormal frequencies would be exactly $e^{\Ups_0/2}\omega_{\rm Sch}$, where $\omega_{\rm Sch}$ are the Schwarzschild frequencies. The halo changes the potential only at $r>\rin$, where the outgoing wave is partly reflected back. The methods that use only the vicinity of the peak of the potential, such as the WKB method, cannot see this effect. To find how much it changes the modes, we solve the problem in the following way. We introduce the logarithmic derivative $y=d\ln\psi/dr_*$, which satisfies the equation
\begin{equation}\label{eq:riccati}
    \frac{dy}{dr}=-\frac{y^2+\omega^2-V}{ \sqrt{f(1-2m/r)}} .
\end{equation}
Eq.~(\ref{eq:riccati}) follows directly from~(\ref{eq:master}), since $d^2\psi/dr_*^2=\psi\,(dy/dr_*+y^2)$. The boundary conditions of the quasinormal modes are $y\to-i\omega$ at the horizon and $y\to i\omega$ at infinity. The advantage of this equation is that for the integration in the proper direction the required solution is the stable one. In the inner region, we start from the Frobenius series of the ingoing solution at the horizon and integrate~(\ref{eq:riccati}) up to $r=\rin$. We stress that this is not the continued-fraction method of Leaver~\cite{Leaver1985}: the series~(\ref{eq:frob}) is used only to start the numerical integration near the horizon, and the boundary condition at infinity is imposed by the integration along the complex line. For $\tan\beta>|{\rm Im}\,\omega|/{\rm Re}\,\omega$, the outgoing solution decreases along this line and the integration is stable~\cite{Andersson1992,Glampedakis2003}. The quasinormal frequencies are the roots of the equation $y_{\rm in}(\rin)=y_{\rm out}(\rin)$, which we solve by the secant method starting from the redshifted Schwarzschild frequency. The details are given in Appendix~\ref{app:num}. For $M=0$, this method reproduces the fundamental $\ell=2$ and $\ell=3$ modes of the Schwarzschild BH, $\MBH\omega_{\rm Sch}=0.37367168-0.08896232i$ and $0.59944329-0.09270305i$.

\subsection{Quasinormal modes}

\begin{table*}[t]
\caption{\label{tab:qnm} Fundamental axial quasinormal mode with $\ell=2$ of the BH in the halo with the inner edge $\rin=6\MBH$. Here $\delta=\omega/(e^{\Ups_0/2}\omega_{\rm Sch})-1$ is the deviation from the redshifted Schwarzschild mode.}
\begin{ruledtabular}
\begin{tabular}{rrcccc}
$M/\MBH$ & $a/\MBH$ & $e^{\Ups_0/2}$ & $\MBH\omega$ & ${\rm Re}\,\delta$ & ${\rm Im}\,\delta$ \\
\hline
$1$ & $10$ & $0.966764$ & $0.361234-0.085984i$ & $-6.2\times10^{-5}$ & $4.4\times10^{-5}$ \\
$10$ & $10^2$ & $0.925491$ & $0.345824-0.082332i$ & $-1.8\times10^{-5}$ & $2.3\times10^{-6}$ \\
$10^2$ & $10^3$ & $0.908842$ & $0.339608-0.080853i$ & $-2.0\times10^{-6}$ & $8.0\times10^{-8}$ \\
$10^3$ & $10^4$ & $0.905444$ & $0.338339-0.080550i$ & $-2.0\times10^{-7}$ & $6.2\times10^{-9}$ \\
$1$ & $10^2$ & $0.992287$ & $0.370789-0.088276i$ & $-1.8\times10^{-6}$ & $2.2\times10^{-7}$ \\
$10$ & $10^3$ & $0.990487$ & $0.370117-0.088116i$ & $-2.0\times10^{-7}$ & $7.8\times10^{-9}$ \\
$10^2$ & $10^4$ & $0.990116$ & $0.369978-0.088083i$ & $-2.0\times10^{-8}$ & $6\times10^{-10}$ \\
$1$ & $10^3$ & $0.999045$ & $0.373315-0.088877i$ & $-2.0\times10^{-8}$ & $8\times10^{-10}$ \\
\end{tabular}
\end{ruledtabular}
\end{table*}

The fundamental $\ell=2$ modes are given in Tab.~\ref{tab:qnm}. One can see from this table that the real part of the frequency and the damping rate decrease with increasing the compactness of the halo $M/a$, and that the modes coincide with the redshifted Schwarzschild modes with very high accuracy. For $a\gtrsim100\MBH$, the deviation is well described by
\begin{equation}\label{eq:fit}
    \frac{\omega}{e^{\Ups_0/2}\omega_{\rm Sch}}-1\approx-0.02\,\frac{M\MBH}{a^2} ,
\end{equation}
and its imaginary part is smaller than the real one by about one order of magnitude or more. The deviation is proportional to $M/a^2$, i.e., to the density of the halo near the BH, while the redshift is governed by the compactness $M/a$. We have found deviations of the same order for other positions of the edge and for $\ell=3$. For example, for $M=10\MBH$, $a=1000\MBH$, we obtain ${\rm Re}\,\delta=4.6\times10^{-7}$ for $\rin=10\MBH$, and $\delta=(1.3-3.4i)\times10^{-8}$ for $\ell=3$ and $\rin=6\MBH$.

\begin{table*}[t]
\caption{\label{tab:comp} Comparison of the present solution with the solutions of Shen, Wang, and Yin (SWY)~\cite{Shen2025} and Cardoso \textit{et al.}~\cite{Cardoso2022} for the same $M$ and $a$; in the first two solutions $\rin=6\MBH$. The redshift factor of the light ring, $3\sqrt{3}\MBH\Omega_{\rm LR}$, is equal to $e^{\Ups_0/2}$ in the solutions with the inner edge. The last two columns are the fundamental axial $\ell=2$ modes.}
\begin{ruledtabular}
\begin{tabular}{rrccccc}
 & & \multicolumn{3}{c}{$3\sqrt{3}\MBH\Omega_{\rm LR}$} & \multicolumn{2}{c}{$\MBH\omega$} \\
$M/\MBH$ & $a/\MBH$ & present & SWY & Cardoso \textit{et al.} & present & SWY \\
\hline
$1$ & $10$ & $0.966764$ & $0.963811$ & $0.923833$ & $0.361234-0.085984i$ & $0.360131-0.085712i$ \\
$10$ & $10^2$ & $0.925491$ & $0.921140$ & $0.904457$ & $0.345824-0.082332i$ & $0.344197-0.081942i$ \\
$10^2$ & $10^3$ & $0.908842$ & $0.905263$ & $0.901983$ & $0.339608-0.080853i$ & $0.338270-0.080534i$ \\
$1$ & $10^2$ & $0.992287$ & $0.992052$ & $0.990306$ & $0.370789-0.088276i$ & $0.370701-0.088255i$ \\
$10$ & $10^3$ & $0.990487$ & $0.990397$ & $0.990046$ & $0.370117-0.088116i$ & $0.370083-0.088108i$ \\
$10^2$ & $10^4$ & $0.990116$ & $0.990073$ & $0.990020$ & $0.369978-0.088083i$ & $0.369962-0.088079i$ \\
\end{tabular}
\end{ruledtabular}
\end{table*}

Now let us compare these results with the ones in the other solutions of Tab.~\ref{tab:models}. For the solution of~\cite{Shen2025}, we have calculated the metric function $f$ by the numerical integration of the second equation of~(\ref{eq:field}) and found the quasinormal modes by the same method. For the solution of~\cite{Cardoso2022}, we have calculated the frequency of the light ring from its closed form. The results are given in Tab.~\ref{tab:comp}. One can see from this table that the modes in our solution and in the solution of~\cite{Shen2025} differ by $(3-5)\times10^{-3}$ for $M/a=0.1$ and by less than $3\times10^{-4}$ for $M/a=0.01$. This difference is completely explained by the difference of the redshift factors, which is of the second order in the small parameters. Moreover, in the solution of~\cite{Shen2025}, the modes also coincide with the redshifted Schwarzschild ones, and the deviation is ${\rm Re}\,\delta\approx-0.024\,M\MBH/a^2$ for $a\gtrsim100\MBH$, which is very close to~(\ref{eq:fit}). Thus, the conclusion that the quasinormal modes are the redshifted Schwarzschild modes does not depend on the details of the model. This is in agreement with the results of~\cite{Pezzella2025}, where a universal relation between the matter environment and the redshifted vacuum modes was found for the axial modes of BHs in generic matter profiles. The redshift factor in the solution of~\cite{Cardoso2022} is smaller, which can be related to the matter located between the horizon and $6\MBH$ in that solution. For $M/a=0.1$, it differs from ours by $0.8\%$ for $a=10^3\MBH$ and by $4\%$ for $a=10\MBH$, and for $M/a=0.01$ by $0.2\%$ or less. Finally, the fit of the fundamental mode obtained in~\cite{Cardoso2022}, $\omega/\omega_{\rm Sch}\approx1-1.1M/a$, gives $0.989$ for $M/a=0.01$, which agrees with our values of $e^{\Ups_0/2}$ within $0.4\%$. For $M/a=0.1$, it gives $0.89$, and the difference from our values is from $2\%$ to $8\%$, which is again the effect of the second order in $M/a$.

It was found in~\cite{Cardoso2022,Pezzella2025} that the dominant effect of the halo on the quasinormal modes is the redshift, and in~\cite{Spieksma2025} that in the presence of the environment, the ringdown still allows one to extract the redshifted mass of the BH. Our results agree with these conclusions. In the solution with the inner edge, the redshift has a simple explanation, since the region where the modes are formed is the Schwarzschild spacetime with the rescaled time, and our calculations show how small the deviation from the pure redshift is. For the galaxies $a\gtrsim10^{4}M$~\cite{Cardoso2022}, so that the deviation~(\ref{eq:fit}) is smaller than the redshift correction $M/a$ by many orders of magnitude. For the values of the Milky Way given in Sec.~\ref{sec:orbits}, Eq.~(\ref{eq:fit}) gives $|\delta|\approx5\times10^{-19}$. Thus, the quasinormal frequencies cannot distinguish the halo from a change of the BH mass by the factor $e^{-\Ups_0/2}$.

\subsection{Evolution of the perturbations in time}

\begin{figure*}[t]
\includegraphics[width=0.49\textwidth]{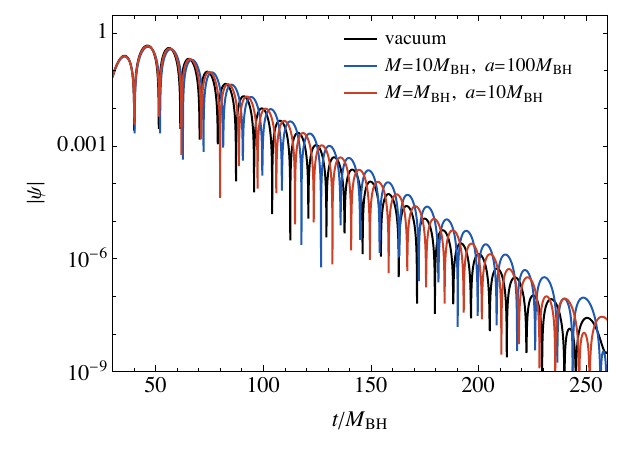}
\includegraphics[width=0.49\textwidth]{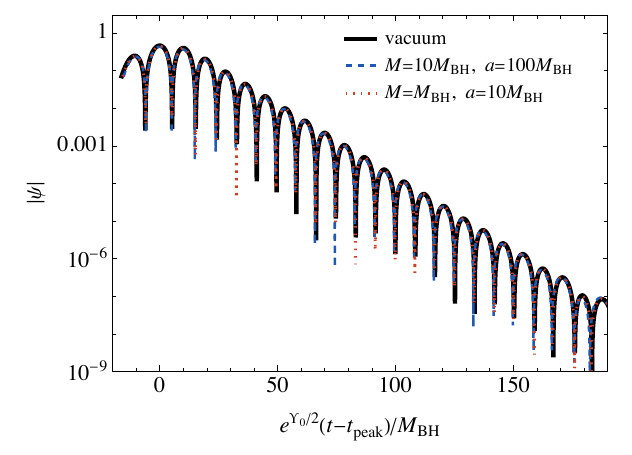}
\caption{\label{fig:td} Left panel: time evolution of the axial $\ell=2$ perturbation at $r_*=40\MBH$ for the Schwarzschild BH (black) and for the BH in the halos with $M/a=0.1$ and $\rin=6\MBH$. Right panel: the same signals as functions of the rescaled time $e^{\Ups_0/2}(t-t_{\rm peak})$, where $t_{\rm peak}$ is the time of the largest peak. The three curves coincide during the ringdown.}
\end{figure*}

To check these results in an independent way and to see the ringdown itself, we have also solved the time-dependent equation 
\begin{eqnarray}
    \frac{\partial^2\psi}{\partial t^2}-\frac{\partial^2\psi}{\partial r_*^2}+V\psi=0
\end{eqnarray}
for a Gaussian pulse that falls onto the BH~\cite{Vishveshwara1970,Gundlach1994}, as was done for other spacetimes in~\cite{Nagar:2005ea,Toshmatov2015,Konoplya:2022hll,Konoplya:2022xid,Cardoso:2024qie,Toshmatov2024,Zhong:2024ysg}. The numerical scheme is described in Appendix~\ref{app:num}. The signals are shown in Fig.~\ref{fig:td}. In the halo, the oscillations are slower and they decay slower, but after the rescaling of the time by the factor $e^{\Ups_0/2}$, the signals coincide with the Schwarzschild one. To find the quasinormal frequencies from the time-domain signals, we use the Prony method~\cite{Berti2007,Konoplya2011}, in which the signal at equally spaced moments of time is fitted by a sum of damped exponentials, 
\begin{eqnarray}
    \psi(t)\simeq\sum_{k=1}^{p}C_ke^{-i\omega_kt}\ .
\end{eqnarray}
We use the part of the signal with $80\MBH\leq t\leq180\MBH$ sampled with the step $\Delta t=\MBH$, and $p=8$. The fundamental mode is the frequency that is the closest to the redshifted Schwarzschild one. When the interval is shifted or its length is changed by $20\MBH$, or $p=10$ is taken, the frequency changes by less than $\approx10^{-7}$.

\begin{table}[t]
\caption{\label{tab:prony} Frequency $\MBH\omega$ of the fundamental axial $\ell=2$ mode obtained from the time evolution by the Prony (time domain) method in comparison with the values obtained in the frequency domain (Tab.~\ref{tab:qnm}). Here $M$ and $a$ are given in units of $\MBH$ and $\rin=6\MBH$. The first line is the Schwarzschild BH.}
\begin{ruledtabular}
\begin{tabular}{rrcc}
$M$ & $a$ & Time domain & Frequency domain \\
\hline
$0$ & -- & $0.373678-0.088957i$ & $0.373672-0.088962i$ \\
$1$ & $10$ & $0.361240-0.085980i$ & $0.361234-0.085984i$ \\
$10$ & $10^2$ & $0.345829-0.082327i$ & $0.345824-0.082332i$ \\
$10$ & $10^3$ & $0.370124-0.088111i$ & $0.370117-0.088116i$ \\
\end{tabular}
\end{ruledtabular}
\end{table}

We present some values of the quasinormal modes for the fundamental gravitational axial perturbations for various values of $M$ and $a$ obtained via the Prony (time domain) method and frequency domain analysis in Tab.~\ref{tab:prony}. One can see from this table that the frequencies obtained in the time domain agree with the ones obtained in the frequency domain very well. At late times, the ringdown is replaced by the power-law tail~\cite{Price1972}. The tails of BHs surrounded by matter were studied in~\cite{Rosato2025,Alnasheet2025}: they are largely insensitive to the distribution of the matter and at very late times decay as in vacuum, while the amplitude of the initial part of the tail can depend on the environment. We do not study the tails in this paper.

\section{Conclusion}\label{sec:conclusion}

In this paper, we have presented an exact solution for a BH surrounded by an Einstein cluster with the Hernquist-type density and an inner edge, and studied its main properties. The results can be summarized as follows.

(i) The solution is written in elementary functions, Eqs.~(\ref{eq:ups})--(\ref{eq:ups0}). It was obtained with the representation~(\ref{eq:wdef})--(\ref{eq:rhogen}), which reduces the problem to one integral of a freely chosen function. With the edge at $\rin\geq6\MBH$, the solution is free from the two problems of the solution with the matter at the horizon: the matter is located where stable circular orbits exist and all energy conditions are satisfied. We stress that the idea of the inner edge is not new~\cite{Shen2024,Shen2025,Maeda2025,Hassanabadi2026a}. What is new here is the simple form of the metric. Our solution is a modification of the solution of~\cite{Shen2025}, see Tab.~\ref{tab:models} and Eq.~(\ref{eq:relSWY}): the two solutions coincide for the halos of small compactness far from the BH, the density of our halo is smaller near the edge, and the redshift factors and the quasinormal modes differ in the second order in the small parameters, see Tab.~\ref{tab:comp}.

(ii) In the region between the horizon and the edge, the spacetime is exactly the Schwarzschild one with a rescaled time. Hence the light ring, the ISCO, the epicyclic frequencies and all local processes are affected by the halo only through the redshift factor $e^{\Ups_0/2}$ given by~(\ref{eq:ups0}).

(iii) The ratio of the radial epicyclic frequency to the orbital one has the simple form~(\ref{eq:wr}) for any Einstein cluster. The halo makes the precession of the periapsis retrograde outside the radius $r_p\approx(3\MBH^2a^2/M)^{1/3}$.

(iv) The enlargement of the shadow depends on the position of the observer. Only the matter between the edge and the observer contributes to it, and for the observer inside the halo, it is $\approx Mr_o/[a(a+r_o)]$ instead of $M/a$. If the mass of the BH is measured from the motion of stars by the same observer, the effect is three times larger. In any case, for the galaxies, it is far below the accuracy of the present observations.

(v) The axial quasinormal modes coincide with the redshifted Schwarzschild modes up to the relative deviation of the order of $0.02\,M\MBH/a^2$, which is negligible for galaxies. This result is confirmed by the time evolution of the perturbations, from which the frequencies were extracted by the Prony method. Therefore, in order to see the halo in the gravitational-wave signal, one has to look at effects that are accumulated at large distances or over long times, such as the propagation of the waves through the halo and the inspiral of small bodies~\cite{Cardoso2022,Cardoso2022PRL,Speeney2024,Vicente2025}.

Our solution has the same limitations as the other analytic models of this type. The BH does not rotate, the radial pressure is zero, and the density has no spike. Moreover, the stability of the orbits of the particles does not guarantee the stability of the whole configuration: as was discussed in Sec.~\ref{sec:solution}, the speed of sound in our solution is subluminal, but according to~\cite{Fonseca2026} the Einstein clusters with an inner edge are potentially unstable against cracking. The study of the radial perturbations of the present solution is necessary to clarify this question. The representation~(\ref{eq:fgen}) may be useful for the last problem. For a spike with $\rho\propto r^{-7/3}$~\cite{Gondolo1999}, one has $w\propto r^{-1/3}$, and the integral in~(\ref{eq:fgen}) is again elementary. We have considered only the axial perturbations. The polar perturbations are coupled to the perturbations of the matter~\cite{Cardoso2022PRL,Speeney2024} and their study in the present spacetime is left for future work.

\begin{acknowledgments}
This research was partially supported by the Ministry of Education and Science of the Republic of Uzbekistan under Grants No. FL-9524114991 and No. FL-10425067111.

In preparing this work, the authors used Claude (model Fable 5.2) in the research process. However, all the numerical results and statements were reviewed and verified by the authors, who take full responsibility for the content of the manuscript.

\end{acknowledgments}

\appendix

\section{Details of the numerical calculations}\label{app:num}

In this Appendix, we give the details of the calculation of the quasinormal modes and of the time evolution. Here we use the units $\MBH=1$.

\textit{Solution at the horizon.} In the region $2<r\leq\rin$, Eq.~(\ref{eq:master}) is the Regge-Wheeler equation with the frequency $\tilde{\omega}=e^{-\Ups_0/2}\omega$. We look for the solution that is ingoing at the horizon in the form
\begin{equation}\label{eq:frob}
    \psi=x^{s}\sum_{n=0}^{\infty}b_nx^n,\qquad x=r-2,\qquad s=-2i\tilde{\omega} .
\end{equation}
The substitution of $\psi=x^su$ into the Regge-Wheeler equation gives
\begin{eqnarray}
    &&r^2\left[x^2u''+(2s+1)xu'+s^2u\right]-xr\left(xu'+su\right)\nonumber\\
    &&\quad+\left[\tilde{\omega}^2r^4-x\ell(\ell+1)r+6x\right]u=0 ,
\end{eqnarray}
with $r=x+2$, and the coefficients of the series~(\ref{eq:frob}) satisfy the recurrence relation
\begin{eqnarray}\label{eq:rec}
    &&4n(n+2s)b_n=-\alpha_nb_{n-1}-\beta_nb_{n-2}\nonumber\\
    &&\qquad\qquad\qquad\quad-8\tilde{\omega}^2b_{n-3}-\tilde{\omega}^2b_{n-4},\nonumber\\
    &&\alpha_n=4(s+n-1)^2-2(s+n-1)\nonumber\\
    &&\qquad\ +32\tilde{\omega}^2-2\ell(\ell+1)+6,\nonumber\\
    &&\beta_n=(s+n-2)^2-(s+n-2)\nonumber\\
    &&\qquad\ +24\tilde{\omega}^2-\ell(\ell+1) ,
\end{eqnarray}
with $b_0=1$ and $b_n=0$ for $n<0$. The series converges for $x<2$. We sum $60$ terms at $x=1/2$, calculate $y=e^{\Ups_0/2}(1-2/r)\psi'/\psi$ there, and then integrate Eq.~(\ref{eq:riccati}) numerically up to $r=\rin$.


\textit{Time evolution.} In the region $r\leq\rin$, the tortoise coordinate is 
\begin{eqnarray}
    r_*=e^{-\Ups_0/2}[r+2\ln\left(\frac{r}{2}-1\right)]\ ,
\end{eqnarray}
and it is inverted with the Lambert function $W$ as 
\begin{eqnarray}
    r=2+2W\exp(e^{\Ups_0/2}\frac{r_*}{2}-1)\ .
\end{eqnarray}
In the halo, $r(r_*)$ is found by the numerical integration of the second equation of~(\ref{eq:master}). The wave equation is solved on the grid with the equal steps $h=0.05$ in $t$ and $r_*$ by the second-order scheme
\begin{eqnarray}
    \psi(t+h,r_*)&=&\left[\psi(t,r_*+h)+\psi(t,r_*-h)\right]\nonumber\\
    &&\times\left[1-\frac{h^2}{2}V(r_*)\right]-\psi(t-h,r_*) ,
\end{eqnarray}
which is equivalent to the scheme of~\cite{Gundlach1994} written in the null coordinates. The initial data is the Gaussian pulse $\psi=\exp[-(r_*+t-10)^2/18]$ moving to the BH, and the signal is taken at $r_*=40$. The frequencies are obtained by the fit of the signal by a damped oscillation in the intervals $t\in[t_1,t_1+70]$ with $t_1=90$, $100$, and $110$.

\bibliographystyle{apsrev4-1}
\bibliography{refs}

@article{Spieksma2025,
  author = {Spieksma, Thomas F. M. and Cardoso, Vitor and Carullo, Gregorio and Della Rocca, Matteo and Duque, Francisco},
  title = {Black Hole Spectroscopy in Environments: Detectability Prospects},
  journal = {Phys. Rev. Lett.},
  volume = {134},
  pages = {081402},
  year = {2025},
  doi = {10.1103/PhysRevLett.134.081402},
  eprint = {2409.05950},
  archivePrefix = {arXiv},
  primaryClass = {gr-qc}
}

@misc{Fonseca2026,
  author = {Fonseca, Dylan S. and Macedo, Caio F. B. and Rodrigues, Manuel E. and Lessa, Leandro A. and Rubiera-Garcia, Diego},
  title = {Can matter surrounding a black hole be modeled by a perfect fluid?},
  year = {2026},
  eprint = {2612.12303},
  archivePrefix = {arXiv},
  primaryClass = {gr-qc}
}

@article{Abreu2007,
  author = {Abreu, H. and Hern{\'a}ndez, H. and N{\'u}{\~n}ez, L. A.},
  title = {Sound speeds, cracking and the stability of self-gravitating anisotropic compact objects},
  journal = {Classical and Quantum Gravity},
  volume = {24},
  pages = {4631--4645},
  year = {2007},
  doi = {10.1088/0264-9381/24/18/005}
}

@article{Herrera1992,
  author = {Herrera, L.},
  title = {Cracking of self-gravitating compact objects},
  journal = {Physics Letters A},
  volume = {165},
  pages = {206--210},
  year = {1992},
  doi = {10.1016/0375-9601(92)90036-L}
}

@article{Rosato2025,
  author = {Rosato, Romeo Felice and Pani, Paolo},
  title = {Universality of late-time ringdown tails},
  journal = {Phys. Rev. D},
  volume = {112},
  pages = {024080},
  year = {2025},
  doi = {10.1103/4yvq-57x6},
  eprint = {2505.08877},
  archivePrefix = {arXiv},
  primaryClass = {gr-qc},
  adsurl = {https://ui.adsabs.harvard.edu/abs/2025PhRvD.112b4080R}
}

@article{Alnasheet2025,
  author = {Alnasheet, Qassim and Cardoso, Vitor and Duque, Francisco and Macedo, Rodrigo Panosso},
  title = {Gravitational-wave tails and memory effect for mergers in astrophysical environments},
  journal = {Phys. Rev. D},
  volume = {112},
  pages = {044066},
  year = {2025},
  doi = {10.1103/yyv5-3y1c},
  eprint = {2508.20238},
  archivePrefix = {arXiv},
  primaryClass = {gr-qc},
  adsurl = {https://ui.adsabs.harvard.edu/abs/2025PhRvD.112d4066A}
}

@article{Nagar:2005ea,
    author = "Nagar, Alessandro and Rezzolla, Luciano",
    title = "{Gauge-invariant non-spherical metric perturbations of Schwarzschild black-hole spacetimes}",
    eprint = "gr-qc/0502064",
    archivePrefix = "arXiv",
    doi = "10.1088/0264-9381/22/16/R01",
    journal = "Class. Quant. Grav.",
    volume = "22",
    pages = "R167",
    year = "2005",
    note = "[Erratum: Class.Quant.Grav. 23, 4297 (2006)]"
}

@article{Berti2007,
  author = {Berti, Emanuele and Cardoso, Vitor and Gonz{\'a}lez, Jos{\'e} A. and Sperhake, Ulrich},
  title = {Mining information from binary black hole mergers: A comparison of estimation methods for complex exponentials in noise},
  journal = {Phys. Rev. D},
  volume = {75},
  pages = {124017},
  year = {2007},
  doi = {10.1103/PhysRevD.75.124017},
  eprint = {gr-qc/0701086},
  archivePrefix = {arXiv},
  primaryClass = {gr-qc},
  adsurl = {https://ui.adsabs.harvard.edu/abs/2007PhRvD..75l4017B}
}

@article{Cardoso:2024qie,
    author = "Cardoso, Vitor and Mukohyama, Shinji and Oshita, Naritaka and Takahashi, Kazufumi",
    title = "{Black holes, multiple propagation speeds, and energy extraction}",
    eprint = "2404.05790",
    archivePrefix = "arXiv",
    primaryClass = "gr-qc",
    reportNumber = "YITP-24-44, IPMU24-0014, RIKEN-iTHEMS-Report-24",
    doi = "10.1103/PhysRevD.109.124036",
    journal = "Phys. Rev. D",
    volume = "109",
    number = "12",
    pages = "124036",
    year = "2024"
}

@article{Zhong:2024ysg,
    author = "Zhong, Zhen and Cardoso, Vitor and Chen, Yifan",
    title = "{Dynamical Lensing Tomography of Black Hole Ringdowns}",
    eprint = "2408.10303",
    archivePrefix = "arXiv",
    primaryClass = "gr-qc",
    doi = "10.1103/PhysRevLett.134.211402",
    journal = "Phys. Rev. Lett.",
    volume = "134",
    number = "21",
    pages = "211402",
    year = "2025"
}

@article{Konoplya:2022hll,
    author = "Konoplya, R. A. and Zinhailo, A. F. and Kunz, J. and Stuchlik, Z. and Zhidenko, A.",
    title = "{Quasinormal ringing of regular black holes in asymptotically safe gravity: the importance of overtones}",
    eprint = "2206.14714",
    archivePrefix = "arXiv",
    primaryClass = "gr-qc",
    doi = "10.1088/1475-7516/2022/10/091",
    journal = "JCAP",
    volume = "10",
    pages = "091",
    year = "2022"
}

@article{Konoplya:2022xid,
    author = "Konoplya, R. A. and Zhidenko, A.",
    title = "{Nonoscillatory gravitational quasinormal modes and telling tails for Schwarzschild{\textendash}de Sitter black holes}",
    eprint = "2209.12058",
    archivePrefix = "arXiv",
    primaryClass = "gr-qc",
    doi = "10.1103/PhysRevD.106.124004",
    journal = "Phys. Rev. D",
    volume = "106",
    number = "12",
    pages = "124004",
    year = "2022"
}

@article{Kormendy2013,
  author = {Kormendy, John and Ho, Luis C.},
  title = {Coevolution (Or Not) of Supermassive Black Holes and Host Galaxies},
  journal = {Annu. Rev. Astron. Astrophys.},
  volume = {51},
  pages = {511},
  year = {2013},
  doi = {10.1146/annurev-astro-082708-101811},
  eprint = {1304.7762},
  archivePrefix = {arXiv},
  primaryClass = {astro-ph.CO},
  adsurl = {https://ui.adsabs.harvard.edu/abs/2013ARA&A..51..511K}
}

@article{Bertone2005,
  author = {Bertone, Gianfranco and Hooper, Dan and Silk, Joseph},
  title = {Particle dark matter: evidence, candidates and constraints},
  journal = {Phys. Rep.},
  volume = {405},
  pages = {279},
  year = {2005},
  doi = {10.1016/j.physrep.2004.08.031},
  eprint = {hep-ph/0404175},
  archivePrefix = {arXiv},
  primaryClass = {hep-ph},
  adsurl = {https://ui.adsabs.harvard.edu/abs/2005PhR...405..279B}
}

@article{EHT2019,
  author = {Akiyama, Kazunori and others},
  collaboration = {Event Horizon Telescope Collaboration},
  title = {First {M87} Event Horizon Telescope Results. {I}. The Shadow of the Supermassive Black Hole},
  journal = {Astrophys. J. Lett.},
  volume = {875},
  pages = {L1},
  year = {2019},
  doi = {10.3847/2041-8213/ab0ec7},
  eprint = {1906.11238},
  archivePrefix = {arXiv},
  primaryClass = {astro-ph.GA},
  adsurl = {https://ui.adsabs.harvard.edu/abs/2019ApJ...875L...1E}
}

@article{EHT2022,
  author = {Akiyama, Kazunori and others},
  collaboration = {Event Horizon Telescope Collaboration},
  title = {First {S}agittarius {A}* Event Horizon Telescope Results. {I}. The Shadow of the Supermassive Black Hole in the Center of the {M}ilky {W}ay},
  journal = {Astrophys. J. Lett.},
  volume = {930},
  pages = {L12},
  year = {2022},
  doi = {10.3847/2041-8213/ac6674},
  eprint = {2311.08680},
  archivePrefix = {arXiv},
  primaryClass = {astro-ph.HE},
  adsurl = {https://ui.adsabs.harvard.edu/abs/2022ApJ...930L..12E}
}

@article{LIGO2016,
  author = {Abbott, B. P. and others},
  collaboration = {LIGO Scientific Collaboration and Virgo Collaboration},
  title = {Observation of Gravitational Waves from a Binary Black Hole Merger},
  journal = {Phys. Rev. Lett.},
  volume = {116},
  pages = {061102},
  year = {2016},
  doi = {10.1103/PhysRevLett.116.061102},
  eprint = {1602.03837},
  archivePrefix = {arXiv},
  primaryClass = {gr-qc},
  adsurl = {https://ui.adsabs.harvard.edu/abs/2016PhRvL.116f1102A}
}

@misc{LISA2017,
  author = {Amaro-Seoane, Pau and others},
  title = {Laser Interferometer Space Antenna},
  year = {2017},
  doi = {10.48550/arXiv.1702.00786},
  eprint = {1702.00786},
  archivePrefix = {arXiv},
  primaryClass = {astro-ph.IM},
  adsurl = {https://ui.adsabs.harvard.edu/abs/2017arXiv170200786A}
}

@article{Barausse2014,
  author = {Barausse, Enrico and Cardoso, Vitor and Pani, Paolo},
  title = {Can environmental effects spoil precision gravitational-wave astrophysics?},
  journal = {Phys. Rev. D},
  volume = {89},
  pages = {104059},
  year = {2014},
  doi = {10.1103/PhysRevD.89.104059},
  eprint = {1404.7149},
  archivePrefix = {arXiv},
  primaryClass = {gr-qc},
  adsurl = {https://ui.adsabs.harvard.edu/abs/2014PhRvD..89j4059B}
}

@article{Eda2013,
  author = {Eda, Kazunari and Itoh, Yousuke and Kuroyanagi, Sachiko and Silk, Joseph},
  title = {New Probe of Dark-Matter Properties: Gravitational Waves from an Intermediate-Mass Black Hole Embedded in a Dark-Matter Minispike},
  journal = {Phys. Rev. Lett.},
  volume = {110},
  pages = {221101},
  year = {2013},
  doi = {10.1103/PhysRevLett.110.221101},
  eprint = {1301.5971},
  archivePrefix = {arXiv},
  primaryClass = {gr-qc},
  adsurl = {https://ui.adsabs.harvard.edu/abs/2013PhRvL.110v1101E}
}

@article{Macedo2013,
  author = {Macedo, Caio F. B. and Pani, Paolo and Cardoso, Vitor and Crispino, Lu{\'\i}s C. B.},
  title = {Into the Lair: Gravitational-wave Signatures of Dark Matter},
  journal = {Astrophys. J.},
  volume = {774},
  pages = {48},
  year = {2013},
  doi = {10.1088/0004-637X/774/1/48},
  eprint = {1302.2646},
  archivePrefix = {arXiv},
  primaryClass = {gr-qc},
  adsurl = {https://ui.adsabs.harvard.edu/abs/2013ApJ...774...48M}
}

@article{Kavanagh2020,
  author = {Kavanagh, Bradley J. and Nichols, David A. and Bertone, Gianfranco and Gaggero, Daniele},
  title = {Detecting dark matter around black holes with gravitational waves: Effects of dark-matter dynamics on the gravitational waveform},
  journal = {Phys. Rev. D},
  volume = {102},
  pages = {083006},
  year = {2020},
  doi = {10.1103/PhysRevD.102.083006},
  eprint = {2002.12811},
  archivePrefix = {arXiv},
  primaryClass = {gr-qc},
  adsurl = {https://ui.adsabs.harvard.edu/abs/2020PhRvD.102h3006K}
}

@article{Cardoso2022,
  author = {Cardoso, Vitor and Destounis, Kyriakos and Duque, Francisco and Macedo, Rodrigo Panosso and Maselli, Andrea},
  title = {Black holes in galaxies: Environmental impact on gravitational-wave generation and propagation},
  journal = {Phys. Rev. D},
  volume = {105},
  pages = {L061501},
  year = {2022},
  doi = {10.1103/PhysRevD.105.L061501},
  eprint = {2109.00005},
  archivePrefix = {arXiv},
  primaryClass = {gr-qc},
  adsurl = {https://ui.adsabs.harvard.edu/abs/2022PhRvD.105f1501C}
}

@article{Cardoso2022PRL,
  author = {Cardoso, Vitor and Destounis, Kyriakos and Duque, Francisco and Macedo, Rodrigo Panosso and Maselli, Andrea},
  title = {Gravitational Waves from Extreme-Mass-Ratio Systems in Astrophysical Environments},
  journal = {Phys. Rev. Lett.},
  volume = {129},
  pages = {241103},
  year = {2022},
  doi = {10.1103/PhysRevLett.129.241103},
  eprint = {2210.01133},
  archivePrefix = {arXiv},
  primaryClass = {gr-qc},
  adsurl = {https://ui.adsabs.harvard.edu/abs/2022PhRvL.129x1103C}
}

@article{Boehmer2007,
  author = {B{\"o}hmer, C. G. and Harko, T.},
  title = {On {E}instein clusters as galactic dark matter haloes},
  journal = {Mon. Not. R. Astron. Soc.},
  volume = {379},
  pages = {393},
  year = {2007},
  doi = {10.1111/j.1365-2966.2007.11977.x},
  eprint = {0705.1756},
  archivePrefix = {arXiv},
  primaryClass = {gr-qc},
  adsurl = {https://ui.adsabs.harvard.edu/abs/2007MNRAS.379..393B}
}

@article{Hernquist1990,
  author = {Hernquist, Lars},
  title = {An Analytical Model for Spherical Galaxies and Bulges},
  journal = {Astrophys. J.},
  volume = {356},
  pages = {359},
  year = {1990},
  doi = {10.1086/168845},
  adsurl = {https://ui.adsabs.harvard.edu/abs/1990ApJ...356..359H}
}

@article{Dehnen1993,
  author = {Dehnen, W.},
  title = {A Family of Potential-Density Pairs for Spherical Galaxies and Bulges},
  journal = {Mon. Not. R. Astron. Soc.},
  volume = {265},
  pages = {250},
  year = {1993},
  doi = {10.1093/mnras/265.1.250},
  adsurl = {https://ui.adsabs.harvard.edu/abs/1993MNRAS.265..250D}
}

@article{Zhao1996,
  author = {Zhao, Hongsheng},
  title = {Analytical models for galactic nuclei},
  journal = {Mon. Not. R. Astron. Soc.},
  volume = {278},
  pages = {488},
  year = {1996},
  doi = {10.1093/mnras/278.2.488},
  eprint = {astro-ph/9509122},
  archivePrefix = {arXiv},
  primaryClass = {astro-ph},
  adsurl = {https://ui.adsabs.harvard.edu/abs/1996MNRAS.278..488Z}
}

@article{Gondolo1999,
  author = {Gondolo, Paolo and Silk, Joseph},
  title = {Dark Matter Annihilation at the Galactic Center},
  journal = {Phys. Rev. Lett.},
  volume = {83},
  pages = {1719},
  year = {1999},
  doi = {10.1103/PhysRevLett.83.1719},
  eprint = {astro-ph/9906391},
  archivePrefix = {arXiv},
  primaryClass = {astro-ph},
  adsurl = {https://ui.adsabs.harvard.edu/abs/1999PhRvL..83.1719G}
}

@article{Sadeghian2013,
  author = {Sadeghian, Laleh and Ferrer, Francesc and Will, Clifford M.},
  title = {Dark-matter distributions around massive black holes: A general relativistic analysis},
  journal = {Phys. Rev. D},
  volume = {88},
  pages = {063522},
  year = {2013},
  doi = {10.1103/PhysRevD.88.063522},
  eprint = {1305.2619},
  archivePrefix = {arXiv},
  primaryClass = {astro-ph.GA},
  adsurl = {https://ui.adsabs.harvard.edu/abs/2013PhRvD..88f3522S}
}

@article{Ferrer2017,
  author = {Ferrer, Francesc and {Medeiros da Rosa}, Augusto and Will, Clifford M.},
  title = {Dark matter spikes in the vicinity of {K}err black holes},
  journal = {Phys. Rev. D},
  volume = {96},
  pages = {083014},
  year = {2017},
  doi = {10.1103/PhysRevD.96.083014},
  eprint = {1707.06302},
  archivePrefix = {arXiv},
  primaryClass = {astro-ph.CO},
  adsurl = {https://ui.adsabs.harvard.edu/abs/2017PhRvD..96h3014F}
}

@article{Xu2018,
  author = {Xu, Zhaoyi and Hou, Xian and Gong, Xiaobo and Wang, Jiancheng},
  title = {Black hole space-time in dark matter halo},
  journal = {J. Cosmol. Astropart. Phys.},
  volume = {2018},
  number = {09},
  pages = {038},
  year = {2018},
  doi = {10.1088/1475-7516/2018/09/038},
  eprint = {1803.00767},
  archivePrefix = {arXiv},
  primaryClass = {gr-qc},
  adsurl = {https://ui.adsabs.harvard.edu/abs/2018JCAP...09..038X}
}

@article{Bolokhov2025,
  author = {Bolokhov, S. V.},
  title = {Revisiting black holes in dark-matter halos: on consistent solutions to the {E}instein equations},
  journal = {Eur. Phys. J. C},
  volume = {86},
  pages = {576},
  year = {2026},
  doi = {10.1140/epjc/s10052-026-15831-9},
  eprint = {2512.06930},
  archivePrefix = {arXiv},
  primaryClass = {gr-qc},
  adsurl = {https://ui.adsabs.harvard.edu/abs/2026EPJC...86..576B}
}

@article{Konoplya2021,
  author = {Konoplya, R. A.},
  title = {Black holes in galactic centers: Quasinormal ringing, grey-body factors and {U}nruh temperature},
  journal = {Phys. Lett. B},
  volume = {823},
  pages = {136734},
  year = {2021},
  doi = {10.1016/j.physletb.2021.136734},
  eprint = {2109.01640},
  archivePrefix = {arXiv},
  primaryClass = {gr-qc},
  adsurl = {https://ui.adsabs.harvard.edu/abs/2021PhLB..82336734K}
}

@article{Stuchlik2021,
  author = {Stuchl{\'\i}k, Z. and Vrba, J.},
  title = {Supermassive black holes surrounded by dark matter modeled as anisotropic fluid: epicyclic oscillations and their fitting to observed {QPOs}},
  journal = {J. Cosmol. Astropart. Phys.},
  volume = {2021},
  number = {11},
  pages = {059},
  year = {2021},
  doi = {10.1088/1475-7516/2021/11/059},
  eprint = {2110.07411},
  archivePrefix = {arXiv},
  primaryClass = {gr-qc},
  adsurl = {https://ui.adsabs.harvard.edu/abs/2021JCAP...11..059S}
}

@article{Liu2022,
  author = {Liu, Jiayi and Chen, Songbai and Jing, Jiliang},
  title = {Tidal effects of a dark matter halo around a galactic black hole},
  journal = {Chin. Phys. C},
  volume = {46},
  pages = {105104},
  year = {2022},
  doi = {10.1088/1674-1137/ac7856},
  eprint = {2203.14039},
  archivePrefix = {arXiv},
  primaryClass = {gr-qc},
  adsurl = {https://ui.adsabs.harvard.edu/abs/2022ChPhC..46j5104L}
}

@article{Xavier2023,
  author = {Xavier, S{\'e}rgio V. M. C. B. and {Lima Junior}, Haroldo C. D. and Crispino, Lu{\'\i}s C. B.},
  title = {Shadows of black holes with dark matter halo},
  journal = {Phys. Rev. D},
  volume = {107},
  pages = {064040},
  year = {2023},
  doi = {10.1103/PhysRevD.107.064040},
  eprint = {2303.17666},
  archivePrefix = {arXiv},
  primaryClass = {gr-qc},
  adsurl = {https://ui.adsabs.harvard.edu/abs/2023PhRvD.107f4040X}
}

@article{Macedo2024,
  author = {Macedo, Caio F. B. and Rosa, Jo{\~a}o Lu{\'\i}s and Rubiera-Garcia, Diego},
  title = {Optical appearance of black holes surrounded by a dark matter halo},
  journal = {J. Cosmol. Astropart. Phys.},
  volume = {2024},
  number = {07},
  pages = {046},
  year = {2024},
  doi = {10.1088/1475-7516/2024/07/046},
  eprint = {2402.13047},
  archivePrefix = {arXiv},
  primaryClass = {gr-qc},
  adsurl = {https://ui.adsabs.harvard.edu/abs/2024JCAP...07..046M}
}

@article{Destounis2023,
  author = {Destounis, Kyriakos and Kulathingal, Arun and Kokkotas, Kostas D. and Papadopoulos, Georgios O.},
  title = {Gravitational-wave imprints of compact and galactic-scale environments in extreme-mass-ratio binaries},
  journal = {Phys. Rev. D},
  volume = {107},
  pages = {084027},
  year = {2023},
  doi = {10.1103/PhysRevD.107.084027},
  eprint = {2210.09357},
  archivePrefix = {arXiv},
  primaryClass = {gr-qc},
  adsurl = {https://ui.adsabs.harvard.edu/abs/2023PhRvD.107h4027D}
}

@article{Konoplya2022,
  author = {Konoplya, R. A. and Zhidenko, A.},
  title = {Solutions of the {E}instein Equations for a Black Hole Surrounded by a Galactic Halo},
  journal = {Astrophys. J.},
  volume = {933},
  pages = {166},
  year = {2022},
  doi = {10.3847/1538-4357/ac76bc},
  eprint = {2202.02205},
  archivePrefix = {arXiv},
  primaryClass = {gr-qc},
  adsurl = {https://ui.adsabs.harvard.edu/abs/2022ApJ...933..166K}
}

@article{Jusufi2023,
  author = {Jusufi, Kimet},
  title = {Black holes surrounded by {E}instein clusters as models of dark matter fluid},
  journal = {Eur. Phys. J. C},
  volume = {83},
  pages = {103},
  year = {2023},
  doi = {10.1140/epjc/s10052-023-11264-w},
  eprint = {2202.00010},
  archivePrefix = {arXiv},
  primaryClass = {gr-qc},
  adsurl = {https://ui.adsabs.harvard.edu/abs/2023EPJC...83..103J}
}

@article{Daghigh2022,
  author = {Daghigh, Ramin G. and Kunstatter, Gabor},
  title = {Spacetime Metrics and Ringdown Waveforms for Galactic Black Holes Surrounded by a Dark Matter Spike},
  journal = {Astrophys. J.},
  volume = {940},
  pages = {33},
  year = {2022},
  doi = {10.3847/1538-4357/ac940b},
  eprint = {2206.04195},
  archivePrefix = {arXiv},
  primaryClass = {astro-ph.GA},
  adsurl = {https://ui.adsabs.harvard.edu/abs/2022ApJ...940...33D}
}

@misc{Liu2025,
  author = {Liu, Dong and Yang, Yi and Long, Zheng-wen},
  title = {Black holes surrounded by dark matter spike: Spacetime metrics and gravitational wave ringdown waveforms},
  year = {2025},
  doi = {10.48550/arXiv.2501.12213},
  eprint = {2501.12213},
  archivePrefix = {arXiv},
  primaryClass = {gr-qc},
  adsurl = {https://ui.adsabs.harvard.edu/abs/2025arXiv250112213L}
}

@article{Yang2026,
  author = {Yang, Yi and Lambiase, Gaetano and {\"O}vg{\"u}n, Ali and Liu, Dong and Long, Zheng-Wen},
  title = {Ringdown of a black hole sourced by a {B}urkert-density effective anisotropic source},
  journal = {Phys. Rev. D},
  volume = {114},
  pages = {023051},
  year = {2026},
  doi = {10.1103/g39l-hnjp},
  eprint = {2511.07858},
  archivePrefix = {arXiv},
  primaryClass = {gr-qc},
  adsurl = {https://ui.adsabs.harvard.edu/abs/2026PhRvD.114b3051Y}
}

@article{Figueiredo2023,
  author = {Figueiredo, Enzo and Maselli, Andrea and Cardoso, Vitor},
  title = {Black holes surrounded by generic dark matter profiles: Appearance and gravitational-wave emission},
  journal = {Phys. Rev. D},
  volume = {107},
  pages = {104033},
  year = {2023},
  doi = {10.1103/PhysRevD.107.104033},
  eprint = {2303.08183},
  archivePrefix = {arXiv},
  primaryClass = {gr-qc},
  adsurl = {https://ui.adsabs.harvard.edu/abs/2023PhRvD.107j4033F}
}

@article{Speeney2024,
  author = {Speeney, Nicholas and Berti, Emanuele and Cardoso, Vitor and Maselli, Andrea},
  title = {Black holes surrounded by generic matter distributions: Polar perturbations and energy flux},
  journal = {Phys. Rev. D},
  volume = {109},
  pages = {084068},
  year = {2024},
  doi = {10.1103/PhysRevD.109.084068},
  eprint = {2401.00932},
  archivePrefix = {arXiv},
  primaryClass = {gr-qc},
  adsurl = {https://ui.adsabs.harvard.edu/abs/2024PhRvD.109h4068S}
}

@article{Pezzella2025,
  author = {Pezzella, Laura and Destounis, Kyriakos and Maselli, Andrea and Cardoso, Vitor},
  title = {Quasinormal modes of black holes embedded in halos of matter},
  journal = {Phys. Rev. D},
  volume = {111},
  pages = {064026},
  year = {2025},
  doi = {10.1103/PhysRevD.111.064026},
  eprint = {2412.18651},
  archivePrefix = {arXiv},
  primaryClass = {gr-qc},
  adsurl = {https://ui.adsabs.harvard.edu/abs/2025PhRvD.111f4026P}
}

@article{Shen2024,
  author = {Shen, Zibo and Wang, Anzhong and Gong, Yungui and Yin, Shaoyu},
  title = {Analytical models of supermassive black holes in galaxies surrounded by dark matter halos},
  journal = {Phys. Lett. B},
  volume = {855},
  pages = {138797},
  year = {2024},
  doi = {10.1016/j.physletb.2024.138797},
  eprint = {2311.12259},
  archivePrefix = {arXiv},
  primaryClass = {gr-qc},
  adsurl = {https://ui.adsabs.harvard.edu/abs/2024PhLB..85538797S}
}

@article{Shen2025,
  author = {Shen, Zibo and Wang, Anzhong and Yin, Shaoyu},
  title = {Inner radius and energy conditions of dark matter halos surrounding {S}chwarzschild black holes},
  journal = {Phys. Lett. B},
  volume = {862},
  pages = {139300},
  year = {2025},
  doi = {10.1016/j.physletb.2025.139300},
  eprint = {2408.05417},
  archivePrefix = {arXiv},
  primaryClass = {gr-qc},
  adsurl = {https://ui.adsabs.harvard.edu/abs/2025PhLB..86239300S}
}

@article{Maeda2025,
  author = {Maeda, Kei-ichi and Cardoso, Vitor and Wang, Anzhong},
  title = {Einstein cluster as central spiky distribution of galactic dark matter},
  journal = {Phys. Rev. D},
  volume = {111},
  pages = {044060},
  year = {2025},
  doi = {10.1103/PhysRevD.111.044060},
  eprint = {2410.04175},
  archivePrefix = {arXiv},
  primaryClass = {gr-qc},
  adsurl = {https://ui.adsabs.harvard.edu/abs/2025PhRvD.111d4060M}
}

@misc{Hassanabadi2026a,
  author = {Hassanabadi, Hassan and Zare, Soroush},
  title = {Black holes in depleted {D}ehnen dark matter halos with physical inner edges and strong-field observables},
  year = {2026},
  doi = {10.48550/arXiv.2609.23750},
  eprint = {2609.23750},
  archivePrefix = {arXiv},
  primaryClass = {gr-qc},
  adsurl = {https://ui.adsabs.harvard.edu/abs/2026arXiv260923750H}
}

@misc{Hassanabadi2026b,
  author = {Hassanabadi, Hassan and Zare, Soroush},
  title = {A Smoothly Truncated Dark Matter Spike around a Black Hole in an {E}instein-Cluster Model},
  year = {2026},
  doi = {10.48550/arXiv.2611.08145},
  eprint = {2611.08145},
  archivePrefix = {arXiv},
  primaryClass = {gr-qc},
  adsurl = {https://ui.adsabs.harvard.edu/abs/2026arXiv261108145H}
}

@misc{Sadeghi2026,
  author = {Sadeghi, Armin and Firouzjaee, Javad T. and Fakhry, Saeed},
  title = {Black Hole Shadows and Quasinormal Modes with Dark Matter at the Horizon},
  year = {2026},
  doi = {10.48550/arXiv.2610.30312},
  eprint = {2610.30312},
  archivePrefix = {arXiv},
  primaryClass = {gr-qc},
  adsurl = {https://ui.adsabs.harvard.edu/abs/2026arXiv261030312S}
}

@article{Xiong2026,
  author = {Xiong, Wei and Li, Peng-Cheng},
  title = {Black hole spacetimes with dark matter spikes: Energy-momentum tensor and backreaction effects},
  journal = {Phys. Rev. D},
  volume = {113},
  pages = {124045},
  year = {2026},
  doi = {10.1103/dn3c-h4t7},
  eprint = {2511.12570},
  archivePrefix = {arXiv},
  primaryClass = {gr-qc},
  adsurl = {https://ui.adsabs.harvard.edu/abs/2026PhRvD.113l4045X}
}

@misc{Zhao2026,
  author = {Zhao, Yang and Gong, Yungui},
  title = {Dark matter distributions around extreme mass ratio inspirals: effects of radial pressure and relativistic treatment},
  year = {2026},
  doi = {10.48550/arXiv.2602.12022},
  eprint = {2602.12022},
  archivePrefix = {arXiv},
  primaryClass = {gr-qc},
  adsurl = {https://ui.adsabs.harvard.edu/abs/2026arXiv260212022Z}
}

@article{Fernandes2025,
  author = {Fernandes, Pedro G. S. and Cardoso, Vitor},
  title = {Spinning Black Holes in Astrophysical Environments},
  journal = {Phys. Rev. Lett.},
  volume = {135},
  pages = {211403},
  year = {2025},
  doi = {10.1103/9shv-5d21},
  eprint = {2507.04389},
  archivePrefix = {arXiv},
  primaryClass = {gr-qc},
  adsurl = {https://ui.adsabs.harvard.edu/abs/2025PhRvL.135u1403F}
}

@article{Destounis2026,
  author = {Destounis, Kyriakos and Fernandes, Pedro G. S.},
  title = {Environmentally induced chaos: Extreme-mass-ratio systems of rotating black holes in astrophysical environments},
  journal = {Phys. Rev. D},
  volume = {113},
  pages = {044040},
  year = {2026},
  doi = {10.1103/slvg-d6mh},
  eprint = {2508.20191},
  archivePrefix = {arXiv},
  primaryClass = {gr-qc},
  adsurl = {https://ui.adsabs.harvard.edu/abs/2026PhRvD.113d4040D}
}

@article{Datta2026,
  author = {Datta, Sayak and Singha, Chiranjeeb},
  title = {Geometric properties of slowly rotating black holes embedded in matter environments},
  journal = {Phys. Rev. D},
  volume = {113},
  pages = {124052},
  year = {2026},
  doi = {10.1103/hln1-q5hl},
  eprint = {2602.10579},
  archivePrefix = {arXiv},
  primaryClass = {gr-qc},
  adsurl = {https://ui.adsabs.harvard.edu/abs/2026PhRvD.113l4052D}
}

@article{Mitra2025,
  author = {Mitra, Soumodeep and Speeney, Nicholas and Chakraborty, Sumanta and Berti, Emanuele},
  title = {Extreme mass ratio inspirals in rotating dark matter spikes},
  journal = {Phys. Rev. D},
  volume = {112},
  pages = {044030},
  year = {2025},
  doi = {10.1103/ycl1-kx7d},
  eprint = {2505.04697},
  archivePrefix = {arXiv},
  primaryClass = {gr-qc},
  adsurl = {https://ui.adsabs.harvard.edu/abs/2025PhRvD.112d4030M}
}

@article{Vicente2025,
  author = {Vicente, Rodrigo and Karydas, Theophanes K. and Bertone, Gianfranco},
  title = {Fully Relativistic Treatment of Extreme Mass-Ratio Inspirals in Collisionless Environments},
  journal = {Phys. Rev. Lett.},
  volume = {135},
  pages = {211401},
  year = {2025},
  doi = {10.1103/s4wh-x6c4},
  eprint = {2505.09715},
  archivePrefix = {arXiv},
  primaryClass = {gr-qc},
  adsurl = {https://ui.adsabs.harvard.edu/abs/2025PhRvL.135u1401V}
}

@article{Pantig2022,
  author = {Pantig, Reggie C. and {\"O}vg{\"u}n, Ali},
  title = {Dehnen halo effect on a black hole in an ultra-faint dwarf galaxy},
  journal = {J. Cosmol. Astropart. Phys.},
  volume = {2022},
  number = {08},
  pages = {056},
  year = {2022},
  doi = {10.1088/1475-7516/2022/08/056},
  eprint = {2202.07404},
  archivePrefix = {arXiv},
  primaryClass = {astro-ph.GA},
  adsurl = {https://ui.adsabs.harvard.edu/abs/2022JCAP...08..056P}
}

@article{Gohain2024,
  author = {Gohain, Mrinnoy M. and Phukon, Prabwal and Bhuyan, Kalyan},
  title = {Thermodynamics and null geodesics of a {S}chwarzschild black hole surrounded by a {D}ehnen type dark matter halo},
  journal = {Phys. Dark Universe},
  volume = {46},
  pages = {101683},
  year = {2024},
  doi = {10.1016/j.dark.2024.101683},
  eprint = {2407.02872},
  archivePrefix = {arXiv},
  primaryClass = {gr-qc},
  adsurl = {https://ui.adsabs.harvard.edu/abs/2024PDU....4601683G}
}

@article{AlBadawi2025,
  author = {Al-Badawi, Ahmad and Shaymatov, Sanjar and Sekhmani, Yassine},
  title = {Schwarzschild black hole in galaxies surrounded by a dark matter halo},
  journal = {J. Cosmol. Astropart. Phys.},
  volume = {2025},
  number = {02},
  pages = {014},
  year = {2025},
  doi = {10.1088/1475-7516/2025/02/014},
  eprint = {2411.01145},
  archivePrefix = {arXiv},
  primaryClass = {gr-qc},
  adsurl = {https://ui.adsabs.harvard.edu/abs/2025JCAP...02..014A}
}

@article{Jha2025,
  author = {Jha, Sohan Kumar},
  title = {Shadow, {ISCO}, quasinormal modes, {H}awking spectrum, weak gravitational lensing, and parameter estimation of a {S}chwarzschild black hole surrounded by a {D}ehnen type dark matter halo},
  journal = {J. Cosmol. Astropart. Phys.},
  volume = {2025},
  number = {03},
  pages = {054},
  year = {2025},
  doi = {10.1088/1475-7516/2025/03/054},
  eprint = {2407.18509},
  archivePrefix = {arXiv},
  primaryClass = {gr-qc},
  adsurl = {https://ui.adsabs.harvard.edu/abs/2025JCAP...03..054J}
}

@article{AlBadawi2025b,
  author = {Al-Badawi, Ahmad and Shaymatov, Sanjar},
  title = {Quasinormal modes and shadow of {S}chwarzschild black holes embedded in a {D}ehnen-type dark matter halo exhibiting a cloud of strings},
  journal = {Commun. Theor. Phys.},
  volume = {77},
  pages = {035402},
  year = {2025},
  doi = {10.1088/1572-9494/ad89b2},
  adsurl = {https://ui.adsabs.harvard.edu/abs/2025CoTPh..77c5402A}
}

@article{AlBadawi2025c,
  author = {Al-Badawi, Ahmad and Shaymatov, Sanjar},
  title = {Astrophysical properties of static black holes embedded in a {D}ehnen type dark matter halo with the presence of quintessential field},
  journal = {Chin. Phys. C},
  volume = {49},
  pages = {055101},
  year = {2025},
  doi = {10.1088/1674-1137/adb2fd},
  eprint = {2501.15397},
  archivePrefix = {arXiv},
  primaryClass = {gr-qc},
  adsurl = {https://ui.adsabs.harvard.edu/abs/2025ChPhC..49e5101A}
}

@article{Toshmatov2025,
  author = {Toshmatov, Bobir and Ahmedov, Bobomurat and Boydedayev, Azamjon and Ahmedov, Bahodir},
  title = {Dynamics of black hole in dark matter halo: Quasinormal modes},
  journal = {Phys. Rev. D},
  volume = {111},
  pages = {124058},
  year = {2025},
  doi = {10.1103/mphy-svrk},
  adsurl = {https://ui.adsabs.harvard.edu/abs/2025PhRvD.111l4058T}
}

@article{Alloqulov2025,
  author = {Alloqulov, Mirzabek and Xamidov, Tursunali and Shaymatov, Sanjar and Ahmedov, Bobomurat},
  title = {Gravitational waveforms from periodic orbits around a {S}chwarzschild black hole embedded in a {D}ehnen-type dark matter halo},
  journal = {Eur. Phys. J. C},
  volume = {85},
  pages = {798},
  year = {2025},
  doi = {10.1140/epjc/s10052-025-14529-8},
  eprint = {2504.05236},
  archivePrefix = {arXiv},
  primaryClass = {gr-qc},
  adsurl = {https://ui.adsabs.harvard.edu/abs/2025EPJC...85..798A}
}

@article{Uktamov2025,
  author = {Uktamov, Uktamjon and Shaymatov, Sanjar and Ahmedov, Bobomurat and Yuan, Chengxun},
  title = {New analytical model of static black hole with a dark matter halo and parametric constraints through quasiperiodic oscillations},
  journal = {Eur. Phys. J. C},
  volume = {85},
  pages = {1432},
  year = {2025},
  doi = {10.1140/epjc/s10052-025-15171-0},
  eprint = {2505.20031},
  archivePrefix = {arXiv},
  primaryClass = {gr-qc},
  adsurl = {https://ui.adsabs.harvard.edu/abs/2025EPJC...85.1432U}
}

@article{Toshmatov2026,
  author = {Toshmatov, Bobir and Urinboeva, Dilrabohkon and Boydedayev, Azamjon and Abdulazizov, Bahromjon and Atamurotov, Farruh and Abdujabbarov, Ahmadjon},
  title = {Dynamics and relativistic tests of {S}chwarzschild black holes in {D}ehnen dark matter halos},
  journal = {Phys. Dark Universe},
  volume = {53},
  pages = {102393},
  year = {2026},
  doi = {10.1016/j.dark.2026.102393},
  adsurl = {https://ui.adsabs.harvard.edu/abs/2026PDU....5302393T}
}

@article{Gong2026,
  author = {Gong, Hong-Er and Qin, Junlin and Wang, Yusen and Wu, Bofeng and Mai, Zhan-Feng and Zhang, Xiao and Liang, Enwei},
  title = {Shadows and photon spheres of static black holes embedded in a {D}ehnen-(1,4,5/2)-type dark matter halo with a quintessential field},
  journal = {Phys. Dark Universe},
  volume = {53},
  pages = {102431},
  year = {2026},
  doi = {10.1016/j.dark.2026.102431},
  eprint = {2605.19567},
  archivePrefix = {arXiv},
  primaryClass = {gr-qc},
  adsurl = {https://ui.adsabs.harvard.edu/abs/2026PDU....5302431G}
}

@article{Konoplya2026,
  author = {Konoplya, R. A. and Zhidenko, A.},
  title = {Dark matter halo as a source of regular black-hole geometries},
  journal = {Phys. Rev. D},
  volume = {113},
  pages = {043011},
  year = {2026},
  doi = {10.1103/7ptp-9j1t},
  eprint = {2511.03066},
  archivePrefix = {arXiv},
  primaryClass = {gr-qc},
  adsurl = {https://ui.adsabs.harvard.edu/abs/2026PhRvD.113d3011K}
}

@article{Lutfuoglu2025,
  author = {L{\"u}tf{\"u}o{\u{g}}lu, Bekir Can and Shermatov, Abubakir and Rayimbaev, Javlon and Matyoqubov, Muhammad and Sirajiddin, Otaboyev},
  title = {Gravitational spectra and wave propagation in regular black holes supported by a {D}ehnen Halo},
  journal = {Eur. Phys. J. C},
  volume = {85},
  pages = {1484},
  year = {2025},
  doi = {10.1140/epjc/s10052-025-15234-2},
  eprint = {2511.22366},
  archivePrefix = {arXiv},
  primaryClass = {gr-qc},
  adsurl = {https://ui.adsabs.harvard.edu/abs/2025EPJC...85.1484L}
}

@article{Araujo2026,
  author = {Ara{\'u}jo Filho, A. A. and Kumar, Arun and Heidari, N. and Pereira, C. F. S. and Queiroz, Amilcar R. and Bezerra, V. B.},
  title = {A rotating black hole in a {H}ernquist dark matter halo: Horizon geometry, thermodynamics, and quantum emission},
  journal = {Phys. Dark Universe},
  volume = {53},
  pages = {102420},
  year = {2026},
  doi = {10.1016/j.dark.2026.102420},
  eprint = {2606.30962},
  archivePrefix = {arXiv},
  primaryClass = {gr-qc},
  adsurl = {https://ui.adsabs.harvard.edu/abs/2026PDU....5302420A}
}

@article{Regge1957,
  author = {Regge, Tullio and Wheeler, John A.},
  title = {Stability of a {S}chwarzschild Singularity},
  journal = {Phys. Rev.},
  volume = {108},
  pages = {1063},
  year = {1957},
  doi = {10.1103/PhysRev.108.1063},
  adsurl = {https://ui.adsabs.harvard.edu/abs/1957PhRv..108.1063R}
}

@article{Chandrasekhar1991,
  author = {Chandrasekhar, Subrahmanyan and Ferrari, Valeria},
  title = {On the non-radial oscillations of a star},
  journal = {Proc. R. Soc. A},
  volume = {432},
  pages = {247},
  year = {1991},
  doi = {10.1098/rspa.1991.0016},
  adsurl = {https://ui.adsabs.harvard.edu/abs/1991RSPSA.432..247C}
}

@article{Vishveshwara1970,
  author = {Vishveshwara, C. V.},
  title = {Scattering of Gravitational Radiation by a {S}chwarzschild Black-hole},
  journal = {Nature (London)},
  volume = {227},
  pages = {936},
  year = {1970},
  doi = {10.1038/227936a0},
  adsurl = {https://ui.adsabs.harvard.edu/abs/1970Natur.227..936V}
}

@article{Price1972,
  author = {Price, Richard H.},
  title = {Nonspherical Perturbations of Relativistic Gravitational Collapse. {I}. Scalar and Gravitational Perturbations},
  journal = {Phys. Rev. D},
  volume = {5},
  pages = {2419},
  year = {1972},
  doi = {10.1103/PhysRevD.5.2419},
  adsurl = {https://ui.adsabs.harvard.edu/abs/1972PhRvD...5.2419P}
}

@article{Leaver1985,
  author = {Leaver, E. W.},
  title = {An Analytic Representation for the Quasi-Normal Modes of {K}err Black Holes},
  journal = {Proc. R. Soc. A},
  volume = {402},
  pages = {285},
  year = {1985},
  doi = {10.1098/rspa.1985.0119},
  adsurl = {https://ui.adsabs.harvard.edu/abs/1985RSPSA.402..285L}
}

@article{Andersson1992,
  author = {Andersson, Nils},
  title = {A Numerically Accurate Investigation of Black-Hole Normal Modes},
  journal = {Proc. R. Soc. A},
  volume = {439},
  pages = {47},
  year = {1992},
  doi = {10.1098/rspa.1992.0133},
  adsurl = {https://ui.adsabs.harvard.edu/abs/1992RSPSA.439...47A}
}

@article{Glampedakis2003,
  author = {Glampedakis, Kostas and Andersson, Nils},
  title = {`Quick and dirty' methods for studying black-hole resonances},
  journal = {Classical Quantum Gravity},
  volume = {20},
  pages = {3441},
  year = {2003},
  doi = {10.1088/0264-9381/20/15/312},
  eprint = {gr-qc/0304030},
  archivePrefix = {arXiv},
  primaryClass = {gr-qc},
  adsurl = {https://ui.adsabs.harvard.edu/abs/2003CQGra..20.3441G}
}

@article{Gundlach1994,
  author = {Gundlach, Carsten and Price, Richard H. and Pullin, Jorge},
  title = {Late-time behavior of stellar collapse and explosions. {I}. Linearized perturbations},
  journal = {Phys. Rev. D},
  volume = {49},
  pages = {883},
  year = {1994},
  doi = {10.1103/PhysRevD.49.883},
  eprint = {gr-qc/9307009},
  archivePrefix = {arXiv},
  primaryClass = {gr-qc},
  adsurl = {https://ui.adsabs.harvard.edu/abs/1994PhRvD..49..883G}
}

@article{Kokkotas1999,
  author = {Kokkotas, Kostas D. and Schmidt, Bernd G.},
  title = {Quasi-Normal Modes of Stars and Black Holes},
  journal = {Living Rev. Relativity},
  volume = {2},
  pages = {2},
  year = {1999},
  doi = {10.12942/lrr-1999-2},
  eprint = {gr-qc/9909058},
  archivePrefix = {arXiv},
  primaryClass = {gr-qc},
  adsurl = {https://ui.adsabs.harvard.edu/abs/1999LRR.....2....2K}
}

@article{Berti2009,
  author = {Berti, Emanuele and Cardoso, Vitor and Starinets, Andrei O.},
  title = {Quasinormal modes of black holes and black branes},
  journal = {Classical Quantum Gravity},
  volume = {26},
  pages = {163001},
  year = {2009},
  doi = {10.1088/0264-9381/26/16/163001},
  eprint = {0905.2975},
  archivePrefix = {arXiv},
  primaryClass = {gr-qc},
  adsurl = {https://ui.adsabs.harvard.edu/abs/2009CQGra..26p3001B}
}

@article{Konoplya2011,
  author = {Konoplya, R. A. and Zhidenko, Alexander},
  title = {Quasinormal modes of black holes: From astrophysics to string theory},
  journal = {Rev. Mod. Phys.},
  volume = {83},
  pages = {793},
  year = {2011},
  doi = {10.1103/RevModPhys.83.793},
  eprint = {1102.4014},
  archivePrefix = {arXiv},
  primaryClass = {gr-qc},
  adsurl = {https://ui.adsabs.harvard.edu/abs/2011RvMP...83..793K}
}

@article{Cardoso2009,
  author = {Cardoso, Vitor and Miranda, Alex S. and Berti, Emanuele and Witek, Helvi and Zanchin, Vilson T.},
  title = {Geodesic stability, {L}yapunov exponents, and quasinormal modes},
  journal = {Phys. Rev. D},
  volume = {79},
  pages = {064016},
  year = {2009},
  doi = {10.1103/PhysRevD.79.064016},
  eprint = {0812.1806},
  archivePrefix = {arXiv},
  primaryClass = {hep-th},
  adsurl = {https://ui.adsabs.harvard.edu/abs/2009PhRvD..79f4016C}
}

@article{Synge1966,
  author = {Synge, J. L.},
  title = {The escape of photons from gravitationally intense stars},
  journal = {Mon. Not. R. Astron. Soc.},
  volume = {131},
  pages = {463},
  year = {1966},
  doi = {10.1093/mnras/131.3.463},
  adsurl = {https://ui.adsabs.harvard.edu/abs/1966MNRAS.131..463S}
}

@article{Perlick2022,
  author = {Perlick, Volker and Tsupko, Oleg Yu.},
  title = {Calculating black hole shadows: Review of analytical studies},
  journal = {Phys. Rep.},
  volume = {947},
  pages = {1},
  year = {2022},
  doi = {10.1016/j.physrep.2021.10.004},
  eprint = {2105.07101},
  archivePrefix = {arXiv},
  primaryClass = {gr-qc},
  adsurl = {https://ui.adsabs.harvard.edu/abs/2022PhR...947....1P}
}

@article{Toshmatov2015,
  author = {Toshmatov, Bobir and Abdujabbarov, Ahmadjon and Stuchl{\'\i}k, Zden{\v{e}}k and Ahmedov, Bobomurat},
  title = {Quasinormal modes of test fields around regular black holes},
  journal = {Phys. Rev. D},
  volume = {91},
  pages = {083008},
  year = {2015},
  doi = {10.1103/PhysRevD.91.083008},
  eprint = {1503.05737},
  archivePrefix = {arXiv},
  primaryClass = {gr-qc},
  adsurl = {https://ui.adsabs.harvard.edu/abs/2015PhRvD..91h3008T}
}

@article{Toshmatov2024,
  author = {Toshmatov, Bobir and Ahmedov, Bobomurat and Boydedayev, Azamjon and Tojiev, Sardor},
  title = {Quasinormal modes in nonlinear $\sigma$ models in the {E}ddington inspired {B}orn-{I}nfeld gravity},
  journal = {Phys. Rev. D},
  volume = {109},
  pages = {044003},
  year = {2024},
  doi = {10.1103/PhysRevD.109.044003},
  adsurl = {https://ui.adsabs.harvard.edu/abs/2024PhRvD.109d4003T}
}

@article{Psaltis2020,
  author = {Psaltis, Dimitrios and others},
  collaboration = {Event Horizon Telescope Collaboration},
  title = {Gravitational Test beyond the First Post-{N}ewtonian Order with the Shadow of the {M87} Black Hole},
  journal = {Phys. Rev. Lett.},
  volume = {125},
  pages = {141104},
  year = {2020},
  doi = {10.1103/PhysRevLett.125.141104},
  eprint = {2010.01055},
  archivePrefix = {arXiv},
  primaryClass = {gr-qc},
  adsurl = {https://ui.adsabs.harvard.edu/abs/2020PhRvL.125n1104P}
}

@article{GRAVITY2020,
  author = {Abuter, R. and others},
  collaboration = {GRAVITY Collaboration},
  title = {Detection of the {S}chwarzschild precession in the orbit of the star {S2} near the {G}alactic centre massive black hole},
  journal = {Astron. Astrophys.},
  volume = {636},
  pages = {L5},
  year = {2020},
  doi = {10.1051/0004-6361/202037813},
  eprint = {2004.07187},
  archivePrefix = {arXiv},
  primaryClass = {astro-ph.GA},
  adsurl = {https://ui.adsabs.harvard.edu/abs/2020A&A...636L...5G}
}

@article{Einstein1939,
  author = {Einstein, Albert},
  title = {On a Stationary System With Spherical Symmetry Consisting of Many Gravitating Masses},
  journal = {Ann. Math.},
  volume = {40},
  pages = {922},
  year = {1939},
  doi = {10.2307/1968902}
}

\end{document}